\documentclass[a4paper,11pt]{article}
\usepackage{jheppub}
\usepackage{lineno}
\usepackage[ruled,vlined]{algorithm2e}
\usepackage{caption}
\usepackage{amsmath}
\usepackage{cleveref}
\usepackage{physics}
\usepackage{float}
\usepackage[nice]{nicefrac}
\usepackage[normalem]{ulem}
\usepackage{xcolor,colortbl}
\usepackage{graphicx}
\usepackage{subcaption}

\definecolor{LightCyan}{rgb}{1,0.88,1}
\definecolor{LightGrey}{rgb}{0.85,0.85,0.85}

\title{\boldmath Symmetry Aware Neural Quantum States for the $SU(2)$ Minimal BMN}

\author[a]{Giuseppe Carleo,}
\author[a,b]{Joseph Dominicus Lap,}
\author[c]{J. M. Viana Parente Lopes,}
\author[b,c,d]{José Matos,}
\author[a,b,c]{Júlio Oliveira,}
\author[a,b]{Joao Penedones}

\affiliation[a]{Institute of Physics, École Polytechnique Fédérale de Lausanne (EPFL),
  CH-1015 Lausanne, Switzerland}

\affiliation[b]{Fields and Strings Laboratory, Institute of Physics,
  École Polytechnique Fédérale de Lausanne (EPFL),
  Route de la Sorge, CH-1015 Lausanne, Switzerland}

\affiliation[c]{Laboratory of Physics for Materials and Emerging Technologies (LaPMET),
  Centro de F\'isica das Universidades do Minho e Porto (CF-UM-UP),
  Departamento de F\'isica e Astronomia, Faculdade de Ci\^encias,
  Universidade do Porto, Rua do Campo Alegre s/n, 4169-007 Porto, Portugal.}

\affiliation[d]{Fakult\"at f\"ur Physik, Universit\"at Bielefeld,
  Bielefeld, D-33615, Germany}
  
\emailAdd{jsaojose8@gmail.com}
\abstract{
We study the ground state and low-lying spectrum of the $SU(2)$ minimal BMN matrix model using neural quantum states. We construct a variational ansatz that implements the symmetries through a basis of invariant trace operators and incorporates the expected large-field scaling through a WKB-inspired envelope. Combining these ingredients reduces the standard deviation of the local energy by nearly four orders of magnitude relative to an unconstrained Gaussian ansatz. We reduce the ground-state BPS equations to a linear differential equation in two invariant coordinates, which we solve numerically to benchmark the variational results. We obtain ground-state observables up to coupling $g=45$ and derive bounds on their variational errors. Using the natural excited-state variational method, we also compute the eight lowest energies in the $SU(2)$-singlet sector of vanishing $SO(2)$ charge and compare them with Hamiltonian truncation.}
\begin{document}
\maketitle
\newpage

\section{Introduction}\label{sec:intro}
Supersymmetric matrix quantum mechanics provides a nonperturbative formulation of several conjectured gravitational dualities, including the BFSS and BMN models~\cite{Banks:1996vh,Berenstein:2002jq}. Accessing their large-$N$ and strong-coupling regimes requires numerical methods that scale efficiently with the matrix size and accommodate interacting bosonic and fermionic degrees of freedom without prohibitive Hilbert-space truncations. In this work, we investigate neural quantum states as a variational approach to this problem, using the $SU(2)$ minimal BMN matrix model~\cite{Kim:2006wg} as a test case. Its Hamiltonian is
\begin{align}\label{MinimalBMNH_XY}
H &= \text{Tr} \left[ \frac{1}{2}P_{1}^2+\frac{1}{2}P_{2}^2 - \frac{g}{\sqrt{2}}\Lambda \left[ \frac{X_1 + iX_2}{\sqrt{2}}, \Lambda \right] - \frac{g}{\sqrt{2}}\Lambda^\dagger \left[ \frac{X_1 - iX_2}{\sqrt{2}}, \Lambda^\dagger \right] \right]\nonumber\\
&\quad + \text{Tr} \left[ \frac{1}{2}X_1^2+\frac{1}{2}X_2^2 + \frac{3}{2}\Lambda^\dagger \Lambda \right] - \frac{g^2}{2}\operatorname{Tr}\left([X_1, X_2]^2\right) - (N^2 - 1).
\end{align}
Here $X_1$ and $X_2$ are bosonic matrices and $\Lambda^\dagger$ is a complex fermionic matrix. Each matrix is expanded in the $N^2-1$ Hermitian generators $T^a$ of $\mathfrak{su}(N)$,
\begin{equation}
    X_i = X_i^a T^a,\qquad \Lambda^\dagger =  c_a^\dagger T^a,\qquad a=1,\dots,N^2-1,
\end{equation}
with $c_a^{\dagger }$ standard fermionic creation operators. 

Matrix models have been studied using non-perturbative methods, including lattice Monte Carlo~\cite{Anagnostopoulos:2007fw,Catterall:2008yz,Hanada:2008ez,Pateloudis:2022ijr,Bergner:2021goh}, numerical bootstrap~\cite{Han:2020bkb,Kazakov:2021lel,Berenstein:2021loy,Lin:2024vvg,Matos:BMNBootstrap}, Hamiltonian truncation~\cite{Komatsu:2024vmr}, and neural quantum states (NQS)~\cite{Han:2020ilf,Han:2021wds,Rinaldi:2021jbg,Bodendorfer:2024zaf}. The non-perturbative study of matrix quantum mechanics becomes increasingly challenging at large $N$ and strong coupling. Hamiltonian truncation faces the exponential growth of the Hilbert space with the number of degrees of freedom. Path-integral Monte Carlo methods avoid explicit Hilbert-space truncation but can suffer from fermionic sign or phase problems.

NQS offer a alternative approach by representing the wavefunction directly through neural networks, providing a compact parametrization of the many-body state without explicitly constructing a large truncated Hilbert space. Moreover, since the variational Monte Carlo samples the positive Born probability distribution, it avoids the conventional path-integral sign problem. For $N=2$, we reduce the ground-state BPS conditions to a linear differential equation, which we solve using a spectral method app. \ref{app:ExactDiag}. The resulting solution provides an independent benchmark for the variational ansätze. 

Previous applications of neural quantum states to the $SU(2)$ minimal BMN model considered couplings up to $g=1$~\cite{Han:2021wds}. We extend these calculations to $g=45$ (Section~\ref{sec:Groundstate}) by incorporating the symmetries and the expected large-field behavior directly into the variational ansatz (Section~\ref{sec:NQS} and Section~\ref{sec:Asymp}). To assess the accuracy of the resulting wavefunctions, we solve the ground state BPS equations using a spectral method (Appendix~\ref{app:ExactDiag}) and derive bounds on the variational bias of unbounded observables (Section~\ref{sec:vmc-error-control}). We also extend the calculation to excited states using the natural excited-state method~\cite{pfau2024accurate} (Section~\ref{sec:SpectrumMinimalBMN}).

\section{Variational Monte Carlo}\label{sec:VMC}
 Variational Monte Carlo (VMC) combines the variational principle with stochastic sampling to approximate the ground state of a quantum system (see ~\cite{Becca2019VMC} for a review). The first step is to choose a parametrized family of trial wavefunctions $\ket{\psi_\theta}$. The ground state is then approximated by minimizing the expectation value of the Hamiltonian over the parameters, $\theta$. Monte Carlo sampling makes this minimization practical by estimating the energy from a finite sample of configurations, avoiding the exponential cost of integration over the full configuration space.

For a Hamiltonian bounded from below, the variational principle guarantees that any admissible trial state provides an upper bound on the exact ground state energy, $E_0$. The variational energy of the trial state $\ket{\psi_\theta}$ is
\begin{equation}\label{LossEnergy}
E_\theta = \frac{\langle\psi_\theta \vert \hat H\vert \psi_\theta \rangle}{\langle \psi_\theta \vert \psi_\theta \rangle} \geq E_0.
\end{equation}

A configuration is labeled by $s=(x,n)$, where $x$ denotes the bosonic coordinates and $n$ labels a fermionic Fock basis state. We write $\sum_s$ for the combined sum and integral $\sum_n\int\mathrm{d}x$. Inserting the resolution of the identity, $\mathbb I=\sum_s\ket{s}\bra{s}$, lets us write the variational energy as an average of the local energy over configurations,
\begin{equation}\label{LocalEnergy}
    E_\theta
    =\frac{\sum_s|\psi_\theta(s)|^2 E_\text{loc}(s)}{\sum_s|\psi_\theta(s)|^2}
    =\mathbb E\!\left[E_\text{loc}\right],
    \quad
    E_\text{loc}(s)\equiv
    \sum_{s'}\frac{\langle s\vert\hat H\vert s'\rangle\psi_\theta(s')}{\psi_\theta(s)},
\end{equation}
where $\psi_\theta(s)=\langle s\vert\psi_\theta\rangle$ is the wavefunction amplitude at $s$ and the average $\mathbb E[\cdot]$ is taken with respect to the Born distribution
\begin{equation}
    p_\theta(s)=\frac{|\psi_\theta(s)|^2}{\sum_{s'}|\psi_\theta(s')|^2}.
\end{equation}

The local energy also provides a useful diagnostic of the variational state. If $\ket{\psi_\theta}$ is an exact eigenstate with energy $E$, then
\begin{equation}\label{eq:eigenstate}
    E_\text{loc}(s)=E
\end{equation}
for every $s$ in the sampling domain. The fluctuations of the local energy are measured by its standard deviation,
\begin{equation}\label{eq:SigmaEDefinition}
    \sigma_\theta
    \equiv \left[
        \frac{\bra{\psi_\theta}(H-E_\theta)^2\ket{\psi_\theta}}
             {\braket{\psi_\theta}}
    \right]^{1/2}
    = \left[\mathbb E\!\left[|E_\text{loc}(s)-E_\theta|^2\right]\right]^{1/2}.
\end{equation}
Since $\sigma_\theta$ vanishes for an exact eigenstate, its magnitude serves as a diagnostic of wavefunction quality.

The variational parameters are optimized using stochastic reconfiguration (SR)~\cite{Sorella1998,Sorella2001}, a natural-gradient method based on the quantum geometric tensor~\cite{Amari1998,StokesQNG2020}. Unlike ordinary gradient descent, SR follows the geometry of the variational manifold rather than the Euclidean geometry of parameter space. Each SR step updates the parameters according to
\begin{equation}\label{StochReconfUpdateParams}
    \theta_k \longrightarrow \theta_k-\eta\sum_l S_{kl}^{-1}C_l,
\end{equation}
where $\eta$ is the learning rate,
\begin{equation}\label{Skl}
    S_{kl}=2\operatorname{Re}\left\{
    \mathbb E\!\left[\partial_k\log\psi_\theta^*\,\partial_l\log\psi_\theta\right]
    -\mathbb E\!\left[\partial_k\log\psi_\theta^*\right]
     \mathbb E\!\left[\partial_l\log\psi_\theta\right]
    \right\},
\end{equation}
with $\partial_k \equiv \frac{\partial}{\partial \theta_k}$  the derivative with respect to the parameters, and
\begin{equation}\label{Cl}
    C_l=\partial_l E_\theta =2\operatorname{Re}\left\{
    \mathbb E\!\left[(E_\text{loc}-E_\theta)\,\partial_l\log\psi_\theta^*\right]
    \right\}.
\end{equation}
Here $S$ is the metric on the variational manifold, obtained from the real part of the quantum geometric tensor, and $C$ is the energy gradient.
\subsection{Error Estimates in Variational Monte Carlo} \label{sec:vmc-error-control}
\paragraph{} Estimating ground state expectation values from the optimized trial state involves dealing with two sources of error. The first is statistical. For $N_s$ independent samples, the standard error in estimating $\langle\mathcal O\rangle_\theta$ is $\sqrt{\Delta_\theta\mathcal O/N_s}$, where 
\begin{equation}
    \Delta_\theta\mathcal O=\langle\mathcal O ^2\rangle_\theta -\langle\mathcal O\rangle_\theta^2.
\end{equation}The second is variational bias, which arises because the trial state $\ket{\psi_\theta}$ only approximates the ground state. In this section, we derive bounds on the resulting difference between $\langle\mathcal O\rangle_\theta$ and $\langle\mathcal O\rangle_0$ for the energy and other observables.

First, we expand the optimized trial state in exact energy eigenstates,
\begin{equation}
    \ket{\psi_\theta}=\sum_n c_n\ket{\psi_n},
    \qquad
    \hat H\ket{\psi_n}=E_n\ket{\psi_n},
    \qquad
    \sum_n |c_n|^2=1.
\end{equation}
Writing $\Delta_n=E_n-E_0$, the variational error on the energy is
\begin{equation}\label{eq:vmc-energy-error}
    \delta E \equiv E_\theta-E_0
    =\sum_{n>0}|c_n|^2\Delta_n,
\end{equation}
and the deviation from the ground state is measured by the infidelity
\begin{equation}
    \epsilon = 1 - |c_0|^2.
\end{equation}
Combined with $\Delta_n\geq\Delta_1$, eq.~\eqref{eq:vmc-energy-error} gives the Eckart bound \cite{Eckart:1930},
\begin{equation}\label{eq:Eckart}
    \epsilon \leq \frac{\delta E}{\Delta_1}.
\end{equation}
\paragraph{} Since $E_0$ is known exactly in our model, we estimate $\delta E$ by $\hat E_\theta-E_0$, where $\hat E_\theta$ is the Monte Carlo estimate of $E_\theta$. For $N_s$ independent samples, the estimates have standard error $\sigma_\theta/\sqrt{N_s}$. To account for this sampling uncertainty in the Eckart bound, we use an upper estimate for $\delta E$,
\begin{equation}\label{eq:EpsilonBar}
    \overline{\delta E}\equiv\max\bigl(\hat E_\theta-E_0,\,0\bigr)+2\,\frac{\sigma_\theta}{\sqrt{N_s}},
    \qquad
    \bar\epsilon\equiv\frac{\overline{\delta E}}{\Delta_1}.
\end{equation}
When the energy error is not resolved, the energy cannot distinguish between classes of trial wavefunction, and we compare them through $\sigma_\theta$ instead.
\paragraph{} The variational bias can also be bounded for observables such as $\operatorname{Tr}\left(X_1^2+X_2^2\right)$ and $-\operatorname{Tr}\left([X_1,X_2]^2\right)$. As shown in appendix~\ref{app:ObservableInequalities}, these belong to a class of operators, $\mathcal O$, that satisfy
\begin{equation}
    0\leq  \langle\phi|\mathcal O|\phi\rangle \leq a\left(\langle \phi|\hat H|\phi\rangle -E_0\right) + b,
\end{equation}
for any state $\ket{\phi}$. This inequality leads to a two-sided bound on the variational bias (see appendix~\ref{app:FormulaForBoundingError}),
\begin{align}\label{eq:BoundOnObservables}
    \langle\mathcal O\rangle_0 - \langle\mathcal O\rangle_\theta &\le 2\sqrt{\epsilon(1-\epsilon)\,\Delta_\theta\mathcal O} + \epsilon\,(b - \langle\mathcal O\rangle_\theta) + a(1-\epsilon)\,\delta E ,\\
    \langle\mathcal O\rangle_\theta- \langle\mathcal O\rangle_0&\leq 2\sqrt{\epsilon(1-\epsilon)\,\Delta_\theta\mathcal O} +\epsilon\Big(\langle\mathcal O\rangle_\theta - \frac{\Delta_\theta\mathcal O}{\langle\mathcal O\rangle_\theta}\Big),
\end{align}
where the second inequality is only valid when $\frac{\sqrt{1-\epsilon}}{\sqrt \epsilon}\geq \frac{\sqrt{\Delta_\theta \mathcal O}}{{\langle\mathcal O\rangle_\theta}}$. The right-hand side of the first inequality in eq.~\eqref{eq:BoundOnObservables}, denoted by $F(\epsilon)$, need not be monotone in $\epsilon$. However, $F$ is concave and the bound $\langle\mathcal O\rangle_0\leq b$ ensures that $F(1)=b-\langle\mathcal O\rangle_\theta$ also bounds the bias from above. It follows that the inequality remains true when we set $\epsilon=\bar\epsilon$, since $F(\bar\epsilon)\geq\min\{F(\epsilon),F(1)\}$ whenever $\epsilon\leq\bar\epsilon\leq1$.

\subsection{Neural Quantum States}\label{sec:NQS}

Following Carleo and Troyer~\cite{CarleoTroyer2017}, we parametrize the trial wavefunction using neural networks. The incorporation of symmetries into neural quantum states has been explored in condensed-matter physics~\cite{Choo2018Symmetries,HibatAllah2022,Roth2023} and Hamiltonian lattice gauge theory~\cite{Luo2021Gauge,Luo2023Gauge}. We compare two constructions: an ansatz expressed directly in the bosonic coordinates and an ansatz expressed in terms of invariant trace operators. The latter enforces $SU(N)$ invariance and vanishing $SO(2)$ charge independently of the variational parameters.

\subsubsection*{Symmetries and fermionic sector}

The Hamiltonian is invariant under simultaneous $SU(N)$ conjugation of the matrix degrees of freedom and under $SO(2)$ rotations. We target the \(SU(N)\)-singlet sector, imposing this restriction explicitly in the symmetry-aware ansatz. Under an $SU(N)$ gauge transformation, $U$, the bosonic matrices and fermionic creation operators transform by simultaneous conjugation,
\begin{equation}
X_1\to UX_1U^\dagger,\qquad
X_2\to UX_2U^\dagger,\qquad
\Lambda^\dagger\to U\Lambda^\dagger U^\dagger.
\end{equation}
Since traces are invariant under conjugation, we construct our variational ansatz from single- and multi-trace combinations of these matrices, ensuring gauge invariance by construction.

For the $SO(2)$ symmetry, it is convenient to introduce
\begin{equation}
    Z=X_1+iX_2,
    \qquad
    \bar Z=X_1-iX_2,
\end{equation}
which, under an $SO(2)$ rotation by $\alpha$, transform as
\begin{equation}
    Z\rightarrow e^{i\alpha}Z,
    \qquad
    \bar Z\rightarrow e^{-i\alpha}\bar Z,\quad\Lambda^\dagger\rightarrow e^{i\alpha/2}\Lambda^\dagger.
\end{equation}
We use the charge convention
\begin{equation}\label{ConventionChargesSO2}
    q(Z)=+1,
    \qquad
    q(\bar Z)=-1,
    \qquad
    q(\Lambda^\dagger)=+\frac12,
    \qquad
    q(\Lambda)=-\frac12.
\end{equation}
A state is invariant under $SO(2)$ when its total charge vanishes. A state built from $n_Z$ factors of $Z$, $n_{\bar Z}$ factors of $\bar Z$,
and $n_f$ fermionic creation operators has charge
\begin{equation}
    M=n_Z-n_{\bar Z}+\frac{n_f}{2}.
\end{equation}
$M=0$ requires $n_f=2(n_{\bar Z}-n_Z)$ to be even. We work in the singlet, $M=0$ sector, which contains the supersymmetric ground state.

\paragraph{Brute-force ansatz}\paragraph{}
For a fixed bosonic configuration $x$, let $\{\ket{n}\}$ denote the fermionic Fock basis. The brute-force ansatz assigns an independent neural network $f_n(x)$ to each fermionic basis state,
\begin{equation}\label{BruteForceAnsatz}
    \ket{\psi_\theta(x)}=e^{-T}\sum_n f_n(x)\ket{n},
\end{equation}
where the neural-network inputs are the bosonic matrix elements, with no symmetry constraints. The asymptotics of the wavefunction are controlled by $e^{-T}$, which will be discuss in section \ref{sec:Asymp}.

\paragraph{Symmetry-aware ansatz}\paragraph{}\label{TraceOperatorBasis}
We enforce gauge invariance and zero $SO(2)$ charge by expanding the wavefunction in trace operators $\mathcal T_i^{(M=0)}(X,\Lambda^\dagger)$ that satisfy both symmetries. The identity $\mathcal T_0^{(M=0)}=1$ gives the zero-fermion component, while for $SU(2)$ the remaining operators contain two fermionic creation operators and the bosonic factors needed to cancel their $SO(2)$ charge. Each operator is multiplied by a neural-network coefficient $f_i$ that depends only on the bosonic invariants $\mathcal I(X)$. The resulting ansatz takes the form
\begin{equation}\label{eq:SymmetryAwareAnsatz}
    \ket{\psi_\theta(x)}
    =e^{-T(\mathcal I)}
    \sum_i f_i\bigl(\mathcal I(X)\bigr)\,
    \mathcal T_i^{(M=0)}(X,\Lambda^\dagger)\ket{0},
\end{equation}
where $T(\mathcal I)$ is a function that controls the asymptotics of the wavefunction.
Since every term is gauge invariant and has zero $SO(2)$ charge, these symmetries are satisfied independently of the network parameters.

Previous NQS studies of matrix models have imposed gauge invariance by working on a gauge slice~\cite{Han:2020ilf}, adding a penalty proportional to the quadratic Casimir of the gauge generators~\cite{Han:2021wds,Rinaldi:2021jbg,Bodendorfer:2024zaf}, or averaging the wavefunction over gauge transformations~\cite{Han:2021wds,Rinaldi:2021jbg}. Our construction avoids gauge fixing, penalty terms, and the computational cost of repeatedly integrating over the gauge group. The price is that the invariant trace operators must be constructed explicitly. For $SU(2)$, matrix identities reduce the ansatz to three coefficient functions of two bosonic invariants. At larger $N$, the number of independent structures increases, making the construction and evaluation of the ansatz more expensive. Restricting the trace basis can reduce this cost, but may also limit the expressivity of the wavefunction.

For $N=2$, the matrices $Z$, $\bar Z$, and $\Lambda^\dagger$ are traceless $2\times2$ matrices expanded in the $SU(2)$ generators. With the ordering of the fermionic creation operators fixed, we first reduce the bosonic trace structures. For traceless $2\times 2$ bosonic matrices $A$ and $B$, the Cayley--Hamilton identity and its polarization give
\begin{equation}
   AB+BA=\operatorname{Tr}(AB)\mathbb I.
\end{equation}
 The Cayley--Hamilton equations together with properties of $SU(2)$ structure constants, see \cite{Haber:2019sgz} and appendix \ref{app:minimal-bmn-basis}, allow us to reduce longer traces to products of traces containing at most three matrices. 
 
 After imposing zero charge under $SO(2)$, we are left  with two bosonic invariants in the $n_f=0$ sector
\begin{equation}\label{BosonicInvariants}
    \mathcal I
    =\left\{
    \operatorname{Tr}(Z\bar Z),\quad
    \operatorname{Tr}([Z,\bar Z]^2)
    \right\},
\end{equation}
and two fermionic trace structures in the $n_f = 2$ sector
\begin{equation}
    \mathcal T^{(M=0)}
    =\left\{
    \operatorname{Tr}(\bar Z\Lambda^\dagger\Lambda^\dagger),\quad
    \operatorname{Tr}(\bar Z^2)\operatorname{Tr}(Z\Lambda^\dagger\Lambda^\dagger)
    \right\}.
\end{equation}
Together with the vacuum component in the $n_f=0$ sector, the symmetry-aware ansatz has the following form
\begin{equation}\label{N2SymmetryAwareAnsatz}
\begin{split}
    \ket{\psi_\theta}
    =e^{-T(\mathcal I)}\Big[&f_0(\mathcal I)
    +f_1(\mathcal I)\operatorname{Tr}(\bar Z\Lambda^\dagger\Lambda^\dagger)+f_2(\mathcal I)\operatorname{Tr}(\bar Z^2)
       \operatorname{Tr}(Z\Lambda^\dagger\Lambda^\dagger)\Big]\ket{0},
\end{split}
\end{equation}
where $f_0$, $f_1$, and $f_2$ are neural networks and $e^{-T}$ is an invariant asymptotic envelope we will discuss next. Since the neural networks are nonlinear functions, their outputs do not generally have well-defined symmetry charges. By restricting their inputs to the invariant combinations, $\mathcal I$, we ensure that the coefficients are neutral and that the ansatz belongs to the desired symmetry sector. 

\subsection{Asymptotic Wavefunction Envelope}\label{sec:Asymp}

 \paragraph{} The neural network parametrizations in eqs.~\eqref{BruteForceAnsatz} and~\eqref{eq:SymmetryAwareAnsatz} do not constrain the wavefunction at large fields, so nothing guarantees the normalizability that the variational principle requires. This matters most when the activations are bounded, like $\tanh$ or sigmoid, since the network output then saturates at large field. We therefore multiply the neural-network output by an invariant envelope $e^{-T(\mathcal I)}$.

\paragraph{} Our aim is not to find the best envelope for the minimal BMN model. For $N=2$ its asymptotics could be extracted from the equations of Appendix~\ref{app:ExactDiag}. To make the construction applicable to models without such a solution, we rely only on generic information about the potential, namely which directions are flat and how rapidly the potential grows away from them. We compare two envelopes of this kind: a Gaussian, commonly used in NQS applications~\cite{Adams2021GaussianEnvelope,Bedaque2024GaussianEnvelope}, and a WKB-inspired envelope whose exponent grows with a different power of $\operatorname{Tr}(Z\bar Z)$ along commuting and non-commuting directions.
\subsubsection*{Gaussian envelope}
\paragraph{}The naive choice is an isotropic Gaussian envelope 
\begin{equation}\label{RegularTail}
    T_{\rm G}(\mathcal I)=m^2r^2, \qquad r^2\equiv\operatorname{Tr}(Z\bar Z),
\end{equation}
where $m$ is a learnable parameter. This form gives a Gaussian decay which reproduces the quadratic asymptotic exponent expected along commuting directions. 

\subsubsection*{WKB-inspired envelope}
 \paragraph{}The WKB approximation motivates a different scaling when the quartic commutator potential dominates. In one dimension, one can estimate how the wavefunction decays at large $x$ using
\begin{equation}
    \psi(x)\sim\exp\left[-\int^x dx'\sqrt{2\left(V(x')-E\right)}\right].
\end{equation}
In this approximation, for a potential $V(x)\sim x^p$, the wavefunction asymptotes to $ \psi(x)\sim \exp(-c x^{1+p/2})$. Rather than solving the full multidimensional WKB problem, we use this to construct an ansatz for the asymptotic envelope that captures the two qualitatively different regimes corresponding to commuting and non-commuting matrix configurations.

\begin{figure}[H]
    \centering
    \includegraphics[width=0.9\linewidth]{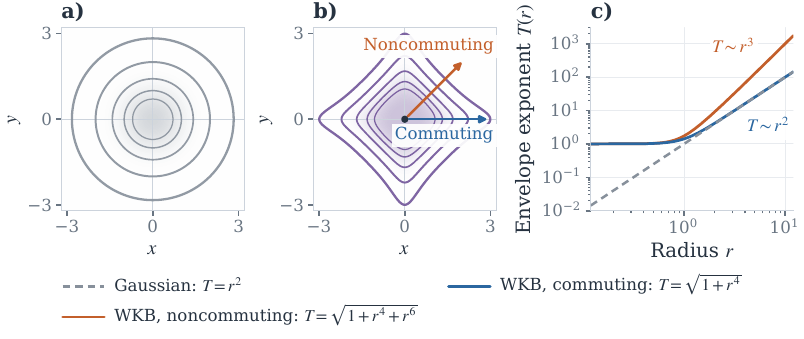}
    \caption{Comparison of Gaussian and WKB-inspired envelopes with fixed coefficients $m^2=\mathcal M=1$ and $\mathcal G=2$.  Equal-amplitude contours on the $SU(2)$ slice $X_1=x\sigma_3/\sqrt{2}$ and $X_2=y\sigma_1/\sqrt{2}$, where $\sigma_i$ are Pauli matrices and $r^2=x^2+y^2$, for: a) Gaussian envelop; b) WKB envelope. Each contour corresponds to a constant relative amplitude $e^{-[T(X)-T(0)]}$. The Gaussian contours are isotropic, while the WKB contours extend further along commuting directions. (c) Asymptotic scaling of the envelope exponent: $T_{\rm WKB}\sim r^2$ along commuting directions and $T_{\rm WKB}\sim r^3$ along generic non-commuting directions, compared with $T_{\rm G}\sim r^2$ in all directions.}
    \label{fig:asymptotic-envelope}
\end{figure}

Under an overall rescaling $X_i\to\lambda X_i$, one has $r^2\sim\lambda^2$ and $-\operatorname{Tr}[X_1,X_2]^2\sim\lambda^4$. Along commuting directions,
\begin{equation}
[X_1,X_2]=0,
\end{equation}
the quartic potential vanishes, and the quadratic mass term determines the asymptotic decay, giving $T\sim r^2$. In contrast, along generic non-commuting directions, the quartic commutator potential dominates, leading to $T\sim r^3$. We therefore construct an envelope that reproduces both asymptotic scalings, without attempting to solve the full WKB equations. To this end, we introduce the positive invariant functions
\begin{equation}
\mathcal M(\mathcal I)=m^2\left[1+\tanh M(\mathcal I)\right],\qquad
\mathcal G(\mathcal I)=\gamma^2\left[1+\tanh G(\mathcal I)\right],
\end{equation}
where $M$ and $G$ are outputs of a neural network and $m$ and $\gamma$ are learnable scales. Our WKB-inspired envelope is then defined by
\begin{equation}\label{WKBTail}
T_{\rm WKB}(\mathcal I)
=\sqrt{
1+r^2\left[
\mathcal M(\mathcal I)r^2
-\mathcal G(\mathcal I)\operatorname{Tr}[X_1,X_2]^2
\right]}.
\end{equation}
The envelope fixes only these two exponents. The coefficients, and the crossover between the two regimes near the commuting directions, are left to the networks. For Hermitian $X_1$ and $X_2$, the commutator is anti-Hermitian, ensuring that the expression under the square root is non-negative. The constant term regularizes the envelope near the origin. As illustrated in fig.~\ref{fig:asymptotic-envelope}, this construction reproduces the expected quadratic decay along commuting directions and cubic decay along generic non-commuting directions.

\section{The ground state of minimal BMN}\label{sec:Groundstate}
We compare four variational ansätze obtained by combining unconstrained and symmetry-constrained networks with Gaussian and WKB-inspired envelopes.

\subsection{Benchmarks} \label{BenchmarkSection}
All multilayer perceptrons (MLP) have three fully connected hidden layers of equal width
$h$, $\tanh$ activations after each hidden layer, biases in every
layer, and a linear output layer. Their layer dimensions are
\begin{equation}
    d_{\mathrm{in}}\longrightarrow h\longrightarrow h
    \longrightarrow h\longrightarrow d_{\mathrm{out}}.
\end{equation}
\begin{figure}[H]
    \centering
    \includegraphics[width=\linewidth]{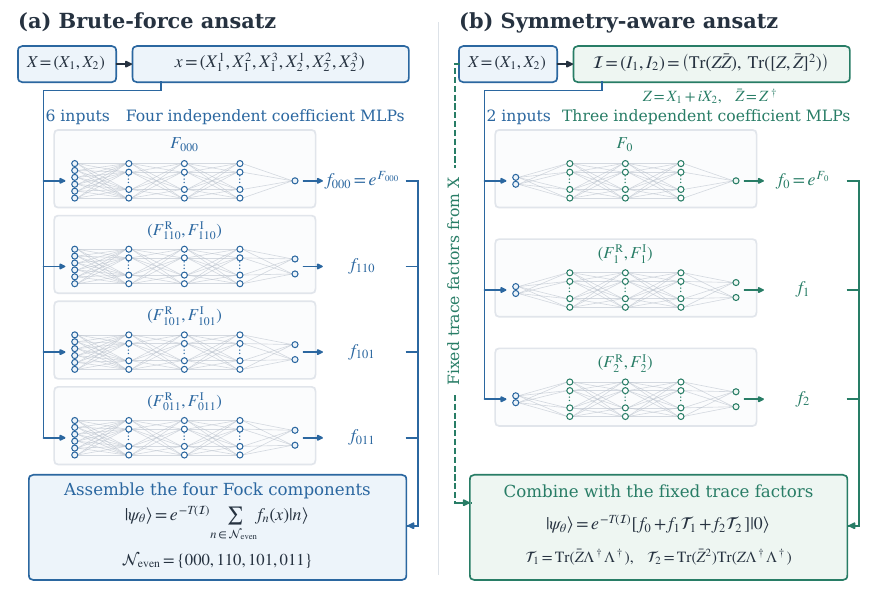}
    \caption{Neural-network constructions for
    (a) the brute-force ansatz of Eq.~\eqref{BruteForceAnsatz}
    and (b) the symmetry-aware ansatz of
    Eq.~\eqref{N2SymmetryAwareAnsatz}.
    The coefficient networks take six bosonic coordinates or
    two invariant inputs, respectively. A single real output
    parametrizes the logarithm of the vacuum prefactor, while
    paired real outputs represent each complex coefficient.
    In (b), these coefficients multiply fixed fermionic trace
    structures. Each model applies a common Gaussian or
    WKB-inspired envelope to all its Fock components.
    Network widths and total parameter counts are given in
    Table~\ref{tab:network-architecture}.}
    \label{fig:ansatz-architecture}
\end{figure}

\begin{table}[H]
    \centering
    \begin{tabular}{llrr}
        \hline
        Ansatz & Envelope & Hidden width $h$ & Parameters \\
        \hline
        Brute-force    & Gaussian & 21 & 4439 \\
        Brute-force    & WKB      & 19 & 4571 \\
        Symmetry-aware & Gaussian & 26 & 4582 \\
        Symmetry-aware & WKB      & 22 & 4475 \\
        \hline
    \end{tabular}
    \caption{Network widths and total trainable parameter counts
    for the benchmark architectures, including the asymptotic
    envelope.}
    \label{tab:network-architecture}
\end{table}
For the brute-force ansatz in Eq.~\eqref{BruteForceAnsatz},
shown in Fig.~\ref{fig:ansatz-architecture}(a), four independent
MLPs take the six bosonic coordinates as inputs.
With the phase convention of Appendix~\ref{app:ExactDiag} ($F(s,0)=1$), the ground state vacuum coefficient is real, so we use the parametrization $f_{000}(x)=e^{F_{000}(x)}$, where $F_{000}$ is a single real network output. The remaining coefficients are given by
\begin{equation}
    f_n(x)=F_n^{\mathrm R}(x)+iF_n^{\mathrm I}(x),
    \qquad n\in\{110,101,011\},
\end{equation}
where $F_n^{\mathrm R}$ and $F_n^{\mathrm I}$ are the two real
outputs of the network associated with the Fock state $\ket{n}$.

The symmetry-aware ansatz in Eq.~\eqref{N2SymmetryAwareAnsatz} uses three independent MLPs, as shown in Fig.~\ref{fig:ansatz-architecture}(b). Each MLP takes the two bosonic invariants $\mathcal I$ defined in Eq.~\eqref{BosonicInvariants} as input. The network outputs parametrize the coefficient functions as
\begin{equation}
    f_0(\mathcal I)=e^{F_0(\mathcal I)},
    \qquad
    f_a(\mathcal I)
    =F_a^{\mathrm R}(\mathcal I)
     +iF_a^{\mathrm I}(\mathcal I),
    \qquad a=1,2.
\end{equation}
The zero-fermion component of the wavefunction is real, so the MLP for its coefficient $f_0$ has a single real output. The MLPs for the complex coefficients $f_1$ and $f_2$ of the fermionic trace structures in Eq.~\eqref{N2SymmetryAwareAnsatz} each have two real outputs, $F_a^R$ and $F_a^I$, which parametrize the real and imaginary parts, respectively.

Both envelopes $e^{-T}$ are considered with both ansatz. The Gaussian envelope adds one trainable parameter $m$. For the WKB envelope, one additional MLP takes $\mathcal I$ as
input and produces the two real functions $M(\mathcal I)$
and $G(\mathcal I)$ used to construct $\mathcal M$ and
$\mathcal G$, the envelope also has two trainable scales, $m$ and $\gamma$.

\begin{figure}[t]
    \centering
    \includegraphics[width=0.8\linewidth]{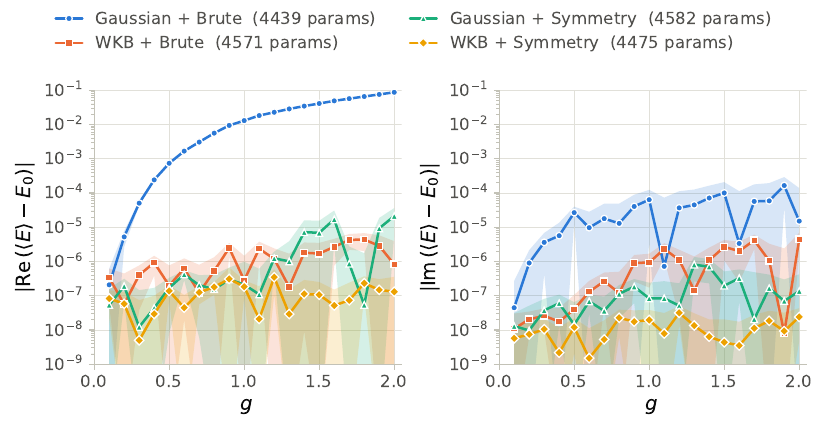}
    \caption{
        Monte Carlo estimates of the variational energy relative to the exact ground state energy $E_0=0$, as a function of the coupling $g$, for the four architectures of Table~\ref{tab:network-architecture}. The left and right panels show the absolute values of the real and imaginary parts, respectively. Shaded bands indicate the Monte Carlo standard errors. The brute-force ansatz with the Gaussian envelope exhibits a statistically resolved deviation from $E_0$ that increases with $g$. For the other three architectures, the deviations remain below $2\times10^{-5}$ and are comparable to the statistical uncertainty. The imaginary parts are compatible with zero for all four architectures, as expected for a Hermitian Hamiltonian.
    }
    \label{fig:EnergyForDifferentArchitectures}
\end{figure}

\begin{figure}[t]
    \centering
    \includegraphics[width=0.8\linewidth]{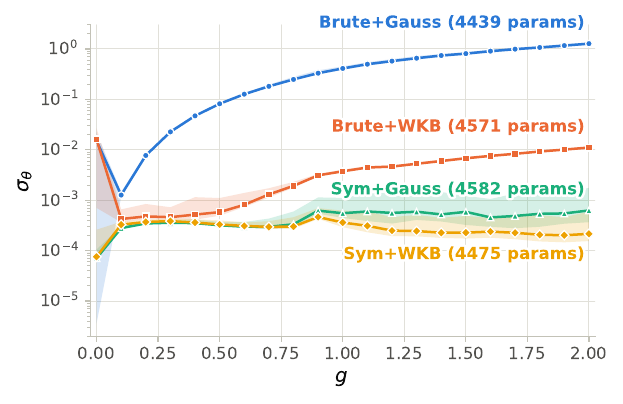}
    \caption{
       Local energy standard deviation $\sigma_\theta$, defined in Eq.~\eqref{eq:SigmaEDefinition}, as a function of the coupling $g$ for the four architectures. The symmetry-aware ansatz with the WKB-inspired envelope yields the smallest $\sigma_\theta$, nearly four orders of magnitude below that of the brute-force Gaussian ansatz.}
    \label{fig:sigmaEvsg}
\end{figure}

Within each architecture, all MLPs use the same hidden width
listed in Table~\ref{tab:network-architecture}. We match the total trainable parameter counts across architectures
to within a few percent, reducing differences in model size as a
source of variation in performance.
Each architecture is trained for the same amount of computational time using 65\,536 Monte Carlo samples on a single NVIDIA A100 (80 GB) GPU. Training begins from randomly initialized parameters at $g=1$. We then vary the coupling in steps of $\Delta g=0.1$, using the
optimized parameters at the preceding coupling to initialize the
neural network at the new coupling. After training, we hold the optimize parameters fixed and collect 512 batches of 65\,536 samples. These are use to compute the observables in Figs. \ref{fig:EnergyForDifferentArchitectures} and \ref{fig:sigmaEvsg}
Figure~\ref{fig:EnergyForDifferentArchitectures} compares the variational energy estimates for the four architectures. The brute-force ansatz with the Gaussian envelope exhibits a statistically resolved deviation from $E_0=0$ that increases with $g$. Introducing the WKB-inspired envelope substantially reduces this deviation. For the remaining three architectures, the energy estimates remain within a few standard errors of $E_0$, so their relative accuracy cannot be determined from the energies alone. We therefore compare the architectures using the local energy standard deviation $\sigma_\theta$.

Figure~\ref{fig:sigmaEvsg} shows that both the symmetry constraints and the WKB-inspired envelope reduce $\sigma_\theta$, with their combination yielding a reduction of nearly four orders of magnitude relative to the brute-force Gaussian ansatz. Although a small $\sigma_\theta$ alone does not distinguish ground and excited states, together with the near-zero energy estimates, it provides evidence of improved ground state accuracy. Moreover, $\sigma_\theta$ grows only slowly with the coupling, supporting the extension of our calculations to stronger coupling.
\newpage
\subsection{Large $g$ results}\label{LargeQResults}
\begin{figure}[H]
    \centering
    \includegraphics[width=0.8\linewidth]{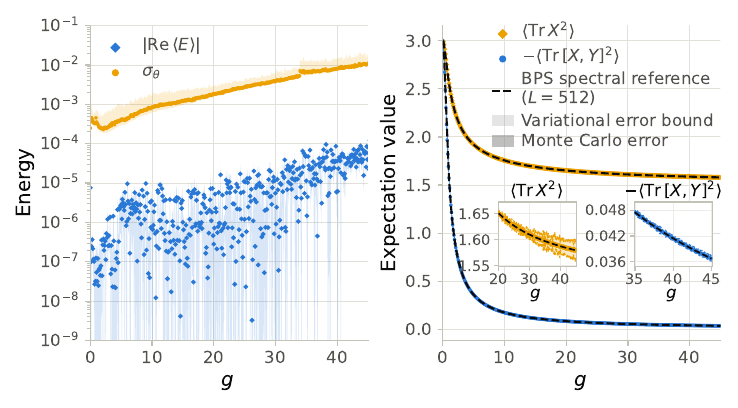}
    \includegraphics[width=0.8\linewidth]{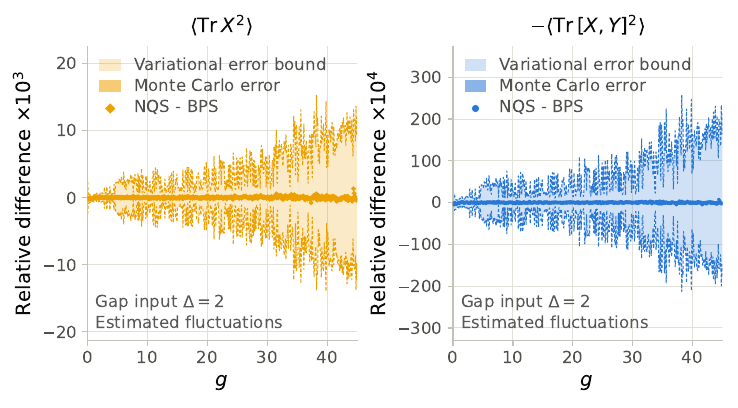}
    \caption{Results for the symmetry-aware ansatz with the WKB-inspired envelope at $0\leq g\leq45$. Top left: absolute real part of the energy estimate (blue diamonds) and local energy standard deviation $\sigma_\theta$ (gold circles). The blue band shows the Monte Carlo standard error. Top right: $\langle\operatorname{Tr}X^2\rangle$ (gold diamonds) and $-\langle\operatorname{Tr}[X_1,X_2]^2\rangle$ (blue circles), compared with the BPS spectral reference at cutoff $L=512$ (black dashed lines; appendix~\ref{app:ExactDiag}). The insets magnify the large-$g$ region and show the variational error bounds of Sec.~\ref{sec:vmc-error-control} (light bands with dashed edges). Bottom: relative deviations $(\mathcal O_{\mathrm{NQS}}-\mathcal O_{\mathrm{ref}})/\mathcal O_{\mathrm{ref}}$, multiplied by $10^3$ for $\langle\operatorname{Tr}X^2\rangle$ (left) and $10^4$ for $-\langle\operatorname{Tr}[X_1,X_2]^2\rangle$ (right). Dark bands show the Monte Carlo standard errors and light bands with dashed edges the variational error bounds, both relative to the reference. The reference lies within the variational bounds at every coupling.}
    \label{fig:ResultsForLargeG}
\end{figure}
\begin{figure}[H]
    \centering
    \includegraphics[width=1.0\linewidth]{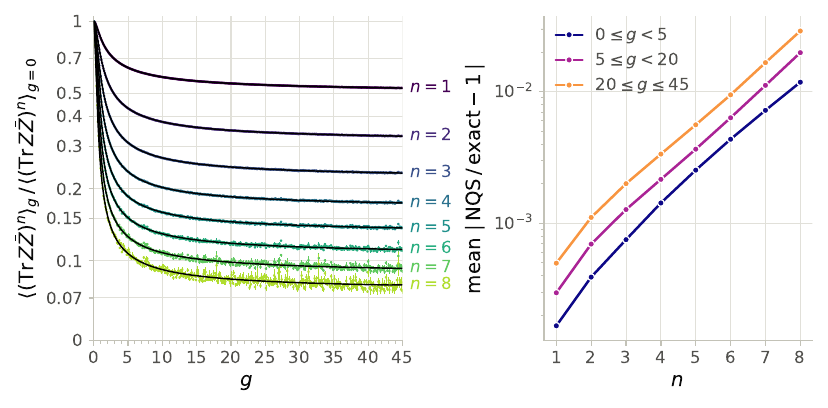}
    \caption{Moments $\langle(\mathrm{Tr}\,Z\bar Z)^n\rangle$, $n=1,\dots,8$, for the ground state
    of the minimal BMN model as a function of the coupling $g$.
    \textbf{Left:} Each moment normalized by its free value at $g=0$.
    Coloured points are the neural quantum state and the black lines are the BPS solution at basis cutoff $L=1024$.
    \textbf{Right:} Mean absolute relative deviation from the BPS solution,
    $\big|\langle(\mathrm{Tr}\,Z\bar Z)^n\rangle_{\mathrm{NQS}}/\langle(\mathrm{Tr}\,Z\bar Z)^n\rangle_{\mathrm{BPS}}-1\big|$, averaged over the couplings in three ranges of $g$, as a function of $n$.}
    \label{fig:HigherMoments}
\end{figure}

\paragraph{} This section focuses on the ground state expectation values of two observables,
\begin{equation}\label{eq:Observables}
\operatorname{Tr} X^2 \equiv \operatorname{Tr}\left(X_1^2+X_2^2\right),
\qquad
-\operatorname{Tr}\left([X_1,X_2]^2\right).
\end{equation}
 We use the symmetry-aware WKB-inspired architecture and training procedure of Section \ref{BenchmarkSection}, increasing the batch size to $262\,144$ samples per optimization step. After training, we freeze the parameters and collect 512 batches which are then use to compute the observables in Figs. \ref{fig:ResultsForLargeG} and \ref{fig:HigherMoments}. The left panel shows that $\sigma_\theta$ grows with $g$ but remains small, around $10^{-2}$ at $g=45$. In the right panel of Fig. \ref{fig:ResultsForLargeG}, we plot the ground state expectation value of each observable. As shown by the relative errors in figure \ref{fig:ResultsForLargeG}, the neural network prediction reproduces the BPS spectral reference described in Appendix \ref{app:ExactDiag}.
The shaded bands in fig.~\ref{fig:ResultsForLargeG} show the Monte Carlo error and the bound on the variational error of Sec.~\ref{sec:vmc-error-control}To estimate the variational error bounds, we assume that the $SU(2)$-singlet, $M=0$ gap satisfies $\Delta_1(g)\geq2$. This is supported by the strong-coupling limits\cite{Komatsu:2024vmr}, $\Delta_1(0)=\lim_{g\to\infty}\Delta_1(g)=2$, and by the finite coupling spectra in Fig.~\ref{fig:SpectrumK8} and Fig.~3 of Ref.~\cite{Komatsu:2024vmr}. With this choice, both observables satisfy the condition for the second inequality in eq.~\eqref{eq:BoundOnObservables}
For the whole range of couplings, the Monte Carlo error stays at a relative size of around $10^{-4}$ for both observables while the variational bound increases.
\paragraph{}We can also consider higher moments such as $\langle (\operatorname{Tr}Z\bar Z)^n\rangle$. Since we lack variational error bounds for these moments, we compare the NQS with the spectral solution of the BPS equation. The left panel of Fig.~\ref{fig:HigherMoments} shows that the variational estimates of the higher moments closely follow the BPS results across the full range of couplings. The right panel shows that the relative difference between the NQS and BPS solution increases with $n$ in all three coupling ranges.
 
\section{The Spectrum of minimal BMN}\label{sec:SpectrumMinimalBMN}\label{sec:NaturalExcitedStates}

\begin{figure}[t]
    \centering
    \includegraphics[width=0.8\linewidth]{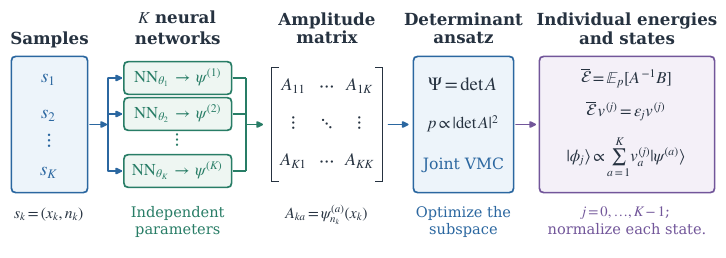}
    \caption{Each of the $K$ neural networks is evaluated on all $K$
    configurations $s_k=(x_k,n_k)$, forming the matrix
    $A_{ka}=\psi^{(a)}_{n_k}(x_k)$.
    The determinant $\Psi=\det A$ defines the joint variational ansatz,
    which is optimized using the methods in section \ref{sec:VMC}.
    After training, diagonalizing
    $\overline{\mathcal E}=\mathbb E_p[A^{-1}B]$, with
    $B_{ka}=(H\psi^{(a)})_{n_k}(x_k)$, yields the variational energies
    and the linear combinations of trial states that approximate
    the individual eigenstates.}
    \label{fig:natural-excited-states-architecture}  
\end{figure}

\paragraph{}The variational framework developed by Pfau et al.~\cite{pfau2024accurate} approximates a low-energy subspace by representing several linearly independent states simultaneously. We test the method by computing the eight lowest states in the $SU(2)$-singlet sector at $M=0$ in the minimal BMN model. As illustrated in Fig. \ref{fig:natural-excited-states-architecture}, we introduce $K$ non-interacting copies of the original system. For $K$ copies of the system, the total Hamiltonian is
\begin{equation}
    \mathbb H
    = \sum_{k=1}^{K}
      \mathbb I^{\otimes(k-1)}
      \otimes H
      \otimes \mathbb I^{\otimes(K-k)}.
\end{equation}
Restricting the trial state to the antisymmetric subspace
$\bigwedge^K\mathcal H$ gives the variational bound
\begin{equation}
    \frac{\langle\Psi|\mathbb H|\Psi\rangle}
         {\langle\Psi|\Psi\rangle}
    \geq \sum_{j=0}^{K-1} E_j,
    \qquad
    0\neq\Psi\in\bigwedge^K\mathcal H,
\end{equation}
where the eigenvalues $E_0\leq E_1\leq\cdots$ are counted
with multiplicity. For $K$ linearly independent trial states, we define
\begin{equation}\label{eq:TotalAnsatz}
    A_{ka}
    = \psi^{(a)}_{n_k}(x_k),
    \qquad
    \Psi_{\boldsymbol n}(\boldsymbol x)
    = \det A.
\end{equation}
The determinant enforces antisymmetry under exchange of complete
copy configurations $(x_k,n_k)$.
The Born distribution for the extended system is
$p(\boldsymbol x,\boldsymbol n)\propto|\det A|^2$ and
the its local energy is
\begin{equation}\label{eq:TotalAnsatzLocalEnergy}
    E_{\mathrm{loc}}(\boldsymbol x,\boldsymbol n)
    = \operatorname{Tr}(A^{-1}B),
    \qquad
    B_{ka} = (H\psi^{(a)})_{n_k}(x_k).
\end{equation}
The energy $\mathbb E[E_{\mathrm{loc}}]$ can therefore be
minimized using the usual VMC procedure described in section \ref{sec:VMC}.
\paragraph{}
The optimization determines a low-energy subspace.
Individual variational energies and states are obtained by
diagonalizing the averaged local energy matrix,
\begin{equation}
    \overline{\mathcal E}
    = \mathbb E_p[A^{-1}B],
    \qquad
    \overline{\mathcal E}\,v^{(j)}
    = \varepsilon_j v^{(j)},
    \qquad
    \ket{\phi_j}
    = \sum_{a=1}^{K} v_a^{(j)}\ket{\psi^{(a)}}.
\end{equation}
The averaged local energy matrix is not necessarily Hermitian, but its eigenvalues are real. Small imaginary parts may arise due to finite Monte Carlo statistics.

\begin{figure}[t]
    \centering
    \includegraphics[width=1.0\linewidth]{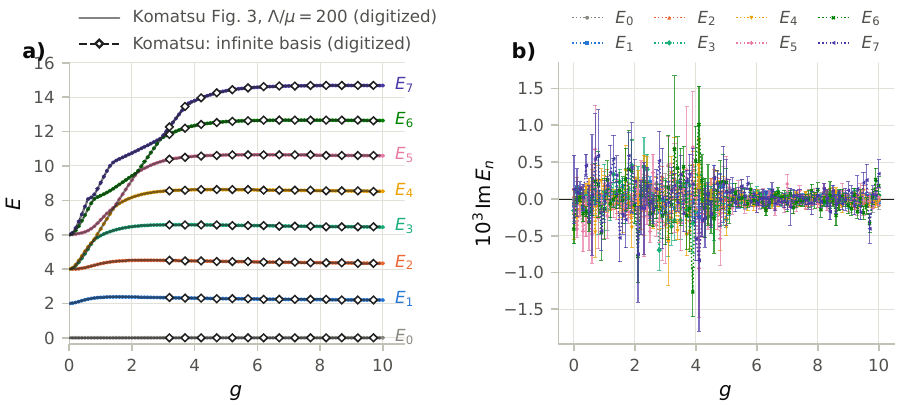}
    \caption{
    Low-lying spectrum of the $SU(2)$ minimal BMN model in the
    zero $SO(2)$-charge sector ($M=0$) as a function of the coupling $g$,
    for the eight lowest levels, $n=0,\ldots,7$, ordered by
    $\operatorname{Re}E_n$ at each coupling.
    (a)~NQS estimates of $\operatorname{Re}E_n$ (colored curves).
    Black open diamonds denote the infinite-cutoff
    ($\Lambda/\mu\to\infty$) Hamiltonian truncation estimate and the
    black line the $\Lambda/\mu=200$ truncation, both digitized from
    Fig.~3 of \cite{Komatsu:2024vmr}.
    (b)~Imaginary part $10^{3}\operatorname{Im}E_n$ of the same NQS
    estimates.
    }
\label{fig:SpectrumK8}
\end{figure}

Using this method, we computed the eight lowest-lying states in the $SU(2)$-singlet, $M=0$ sector using eight independent copies of the symmetry-aware WKB ansatz whose network is described in Fig.~\ref{fig:ansatz-architecture}(b), each with hidden width $h=12$. As shown in Fig.~\ref{fig:SpectrumK8}, the resulting energies agree with the Hamiltonian-truncation results \cite{Komatsu:2024vmr} with a maximal relative error of 1\%.

\newpage{}
\section{Discussion and Future Work}\label{sec:Discussion}
 We have studied the $SU(2)$ minimal BMN model using neural quantum states that incorporate the symmetries and a WKB-inspired asymptotic envelope. We obtain ground state observables in agreement with the numerical reference from the BPS equations, up to $g=45$. We also compute the eight lowest energies in the singlet, $M=0$ sector, finding agreement with Hamiltonian-truncation results to within 1\%.

Our comparison of different architectures shows that incorporating the symmetries and the WKB-inspired envelope substantially improves the accuracy of the variational state. Although several architectures yield ground state energies compatible with the exact value $E_0=0$, their local energy standard deviations differ by several orders of magnitude. Combining both ingredients reduces $\sigma_\theta$ by nearly four orders of magnitude relative to the brute-force Gaussian ansatz. 

Extending this approach to larger $N$ and to the full BMN model presents additional challenges. While the trace basis substantially reduces the number of independent structures for $N=2$, its complexity grows with $N$. In our implementation, the main computational bottleneck is the evaluation of the local energy, particularly the fermionic contributions to $\langle x,n|\psi\rangle$. We are currently working on extending the method to the full BMN model, developing more efficient representations of the fermionic wavefunctions. The results of this work will be presented in a separate publication.

\paragraph{Acknowledgments and AI tools}
\paragraph{}We thank Zakari Denis for early discussions and suggestions in the early stages of this work and Adrien Martina for helpful discussions. JO was supported by FCT - Funda\c{c}\~ao para a Ci\^encia e Tecnologia, through FCT's doctoral grant 2025.05000.BD, 2024.00230.CERN, 2023.17511.ICDT, HORIZON-MSCA-2023-SE-01-101182937-HeI. JM was supported by FCT - Funda\c{c}\~ao para a Ci\^encia e Tecnologia, I.P., through doctoral grant 2021.04743.BD \href{https://doi.org/10.54499/2021.04743.BD}{https://doi.org/10.54499/2021.04743.BD}. JM also thanks the Centro de F\'isica do Porto, funded by the Portuguese Foundation for Science and Technology (FCT) through Strategic Funding UIDB/04650/2020.
This project was supported by FCT's computational grant 2025.09582.CPCA.A2. 
JDL was supported by the EPFL Quantum Science and Engineering Center.
JP is supported by the Swiss National
Science Foundation through the projects 200020\_197160 and 2000-1-240037.
\paragraph{}We used ChatGPT 6.1 Sol, ChatGPT Astra 6 (OpenAI) and Claude Fable 5.2 (Anthropic) to assist in code writing, data analysis, plot generation and some mild text editing. The authors take full responsibility for the validity of the results and for their scientific interpretation.

\appendix
\section{Derivation of the bounds of section \ref{sec:vmc-error-control}}
\subsection{Observable Inequalities}\label{app:ObservableInequalities}
\paragraph{} The Hamiltonian for the $N=2$ minimal BMN model is 
\begin{align}
        H &= \text{Tr} \left[ \frac{1}{2}P_{1}^2+\frac{1}{2}P_{2}^2 - \frac{g^2}{2}[X_1, X_2]^2 - \frac{g}{\sqrt{2}}\Lambda \left[ \frac{X_1 + iX_2}{\sqrt{2}}, \Lambda \right] - \frac{g}{\sqrt{2}}\Lambda^\dagger \left[ \frac{X_1 - iX_2}{\sqrt{2}}, \Lambda^\dagger \right] \right]\nonumber\\
\quad &+ \text{Tr} \left[ \frac{1}{2}X_1^2+\frac{1}{2}X_2^2 + \frac{3}{2}\Lambda^\dagger \Lambda \right] - 3,
\end{align}
where the matrices $X_1$, $X_2$ and $\Lambda^\dagger$ can be expanded in terms of the generators $T^a$ of $SU(2)$,
\begin{equation}
    X_i = X_i^a T^a,\qquad \Lambda^\dagger =  c_a^\dagger T^a,\qquad a=1,\dots,N^2-1, \quad \operatorname{Tr}(T^aT^b)=\delta_{ab}.
\end{equation}
For any state $\ket{\psi}$ belonging to the $M=0$ sector, the following operators have non-negative expectation values 
\begin{equation}
    \operatorname{Tr}\left(P_1^2+P_2^2\right), \operatorname{Tr}\left(X_1^2+X_2^2\right), -\operatorname{Tr}\left([X_1,X_2]^2\right),\hat H.
\end{equation}
The remaining contribution to the Hamiltonian is
\begin{equation}
    \mathcal F =  - \frac{g}{\sqrt{2}}\operatorname{Tr}\left(\Lambda \left[ \frac{X_1 + iX_2}{\sqrt{2}}, \Lambda \right] +\Lambda^\dagger \left[ \frac{X_1 - iX_2}{\sqrt{2}}, \Lambda^\dagger \right]\right)+ \frac{3}{2}\text{Tr} \left[\Lambda^\dagger \Lambda \right] - 3.
\end{equation}
For a Hermitian matrix, $M$, $v^\dagger Mv\ge\lambda_{\rm min}v^\dagger v$, where $\lambda_{\rm min}$ is the lowest eigenvalue of $M$. At fixed $X$ one can use this to conclude that, for any state $\ket{\Psi}$ in the even sector of the Hilbert space,
\begin{equation}
    \langle\Psi|\mathcal F|\Psi\rangle \geq\int d^3X_1d^3X_2 \lambda_{\rm \min}(X)\langle\Psi(X)|\Psi(X)\rangle.
\end{equation}
Diagonalizing $\mathcal F$ over the fermionic degrees of freedom at fixed $X$ shows that
\begin{equation}
    \lambda_{\rm min}= -\tfrac32 - \sqrt{\tfrac94 + 2g^2 \operatorname{Tr}\left(X_1^2+X_2^2\right)},
\end{equation}
and consequently
\begin{equation}
    \hat H \geq \frac{1}{2}\operatorname{Tr}\left(P_1^2+P_2^2\right)+\frac{1}{2}\operatorname{Tr}\left(X_1^2+X_2^2\right)-\frac{g^2}{2}\operatorname{Tr}\left([X_1,X_2]^2\right)-\tfrac32 - \sqrt{\tfrac94 + 2g^2 \operatorname{Tr}\left(X_1^2+X_2^2\right)}.
\end{equation}
Because $\operatorname{Tr}(P_1^2+P_2^2)\geq0$
\begin{equation}\label{eq:FirstOperatorIdentity}
\hat H \geq \frac{1}{2}\operatorname{Tr}\left(X_1^2+X_2^2\right)-\frac{g^2}{2}\operatorname{Tr}\left([X_1,X_2]^2\right)-\tfrac32 - \sqrt{\tfrac94 + 2g^2 \operatorname{Tr}\left(X_1^2+X_2^2\right)}.
\end{equation}
Notice that
\begin{equation}   \sqrt{2g^2\left[\frac{9}{8g^2} +  \operatorname{Tr}\left(X_1^2+X_2^2\right)\right]} 
    \;\le\; \tfrac12 \operatorname{Tr}\left(X_1^2+X_2^2\right)  + \frac{9}{16 g^2}+ g^2,
\end{equation}
by the geometric-arithmetic mean inequality.
Substituting this bound into eq.~\eqref{eq:FirstOperatorIdentity} cancels the mass term and gives
\begin{equation}
    -\mathrm{Tr}[X_1,X_2]^2 \;\le\; \frac{2}{g^2}\,\hat H + 2 + \frac{3}{g^2} + \frac{9}{8g^4}.
\end{equation}
yielding the first operator inequality of the form $\mathcal O\leq a(\hat H-E_0)+b$. 
\paragraph{}To obtain a similar relation for $\operatorname{Tr}(X_1^2+X_2^2)$ we do not need the analysis at fixed $X$. We separate the mass terms from the rest of the Hamiltonian,
\begin{equation}
    \hat H = \hat H_0 + \frac{1}{2}\operatorname{Tr}\left(X_1^2+X_2^2\right) + \frac{3}{2}\operatorname{Tr}\left(\Lambda^\dagger\Lambda\right) - 3,
    \label{eq:MassSplit}
\end{equation}
where
\begin{equation}
    \hat H_0 = \operatorname{Tr}\left[\frac{1}{2}P_1^2+\frac{1}{2}P_2^2-\frac{g^2}{2}[X_1,X_2]^2
    -\frac{g}{\sqrt2}\Lambda\left[\frac{X_1+iX_2}{\sqrt2},\Lambda\right]
    -\frac{g}{\sqrt2}\Lambda^\dagger\left[\frac{X_1-iX_2}{\sqrt2},\Lambda^\dagger\right]\right]
    \label{eq:MasslessHamiltonian}
\end{equation}
is the Hamiltonian of the massless model. The massless model is supersymmetric \cite{Rinaldi:2021jbg}, so $\langle\psi|\hat H_0|\psi\rangle\geq 0$ for any state $|\psi\rangle$.
Since $\operatorname{Tr}(\Lambda^\dagger\Lambda)\geq 0$, eq.~\eqref{eq:MassSplit} can be simplified to
\begin{equation}
    \hat H \geq \frac{1}{2}\operatorname{Tr}\left(X_1^2+X_2^2\right)-3,
\end{equation}
which is the second operator inequality of the form $\mathcal O\leq a(\hat H-E_0)+b$,
\begin{equation}
    \operatorname{Tr}(X_1^2+X_2^2)\;\leq\;2\,\hat H+6 .
    \label{eq:SecondOperatorIdentity}
\end{equation}
The constants $a=2$ and $b=6$ do not depend on the coupling.
\subsection{Formulas for bounding the variational error}\label{app:FormulaForBoundingError}

In this appendix, we derive eq. \eqref{eq:BoundOnObservables}. Given a variational state, $\ket{\psi_\theta}$ and the state we want to approximate, $\ket{\psi_0}$, the distance between them is measured through the infidelity
\begin{equation}
    \epsilon =1 - |\langle \psi_0|\psi_\theta\rangle|^2.
\end{equation}
We can write $\ket{\psi_0}$ as
\begin{equation}
    \ket{\psi_0} = \sqrt{1-\epsilon}\ket{\psi_\theta}+\sqrt\epsilon\ket{\phi},\quad \langle\phi|\psi_\theta\rangle = 0.
\end{equation}
So that
\begin{equation}\label{eq:FirstBoundP1}
    \langle \mathcal O\rangle_0-\langle\mathcal O \rangle_\theta = \epsilon\left(\langle\mathcal O\rangle_\phi -\langle\mathcal O\rangle_\theta\right)  + 2\sqrt{\epsilon(1-\epsilon)}\operatorname{Re}\left[\langle\phi|\mathcal O|\psi_\theta\rangle\right].
\end{equation}

Using the Cauchy–Schwarz inequality,
\begin{equation}
    |\langle\phi|\mathcal O|\psi_\theta\rangle| = |\langle\phi|\mathcal O-\langle\mathcal{O}\rangle_\theta |\psi_\theta\rangle|\leq \| \langle\phi|\| \| \mathcal O-\langle\mathcal{O}\rangle_\theta |\psi_\theta\rangle\| =\sqrt{\Delta_\theta \mathcal O},
\end{equation}
where $\Delta_\theta \mathcal O=\langle\mathcal O^2 \rangle_\theta -\langle\mathcal O\rangle_\theta^2$. So eq. \eqref{eq:FirstBoundP1} becomes
\begin{equation}
        \langle \mathcal O\rangle_0-\langle\mathcal O \rangle_\theta \leq \epsilon\left(\langle O\rangle_\phi -\langle\mathcal O\rangle_\theta\right)  + 2\sqrt{\epsilon(1-\epsilon)\Delta_\theta\mathcal O}.
\end{equation}
Then we use the assumption that $\mathcal O \leq a(\hat H -E_0) +b$
\begin{equation} 
        \langle \mathcal O\rangle_0-\langle\mathcal O \rangle_\theta \leq \epsilon\left(a\langle\hat H-E_0\rangle_\phi +b -\langle\mathcal O\rangle_\theta\right)  + 2\sqrt{\epsilon(1-\epsilon)\Delta_\theta\mathcal O}.
\end{equation}
To compute $\langle\hat H -E_0\rangle_\phi$, we use
\begin{equation}
    \sqrt{\epsilon}\ket{\phi} = \ket{\psi_0}-\sqrt{1-\epsilon}\ket{\psi_\theta},\quad (\hat H -E_0)\ket{\psi_0}=0,
\end{equation}
to conclude that 
\begin{equation}
    \epsilon\,\langle\phi|(\hat H - E_0)|\phi\rangle = (1-\epsilon)\,\langle\psi_\theta|(\hat H - E_0)|\psi_\theta\rangle = (1-\epsilon)\,\delta E ,
\end{equation}
and therefore
\begin{equation}
    \langle\mathcal O\rangle_0 - \langle\mathcal O\rangle_\theta \le 2\sqrt{\epsilon(1-\epsilon)\,\Delta_\theta\mathcal O} + \epsilon\,(b - \langle\mathcal O\rangle_\theta) + a(1-\epsilon)\,\delta E .
\end{equation}
\paragraph{} The other condition on the observables was $\mathcal O \geq 0$. Let $\Phi$ be a normalized state whose overlap with the exact ground state is $S=|\braket{\Phi}{\psi_0}|$, and let $\chi$ be an arbitrary normalized state. Weinhold~\cite{Weinhold:1968,Weinhold:1972} showed that
\begin{equation}\label{eq:WinholdInequality}
    \langle\mathcal O\rangle_0\;\ge\;
    \frac{\Big[\,S\,\big|\bra{\chi}\mathcal O\ket{\Phi}\big|
    -\sqrt{1-S^2}\,\sqrt{\langle\mathcal O^2\rangle_\chi-\big|\bra{\chi}\mathcal O\ket{\Phi}\big|^2}\;\Big]^2}
    {\langle\mathcal O\rangle_\chi},
\end{equation}
when the quantity in square brackets is positive. The tightest bound would follow from choosing $\chi$ and $\Phi$ to maximize the right-hand side of eq.~\eqref{eq:WinholdInequality}. Here we instead take $\chi=\Phi=\psi_\theta$, for which it is easy to compute. In that case the inequality becomes,
\begin{equation}\label{eq:LessGeneralWinholdInequality}
    \langle\mathcal O\rangle_0 \geq \frac{\left [\sqrt{1-\epsilon}\langle\mathcal O\rangle_\theta-\sqrt{\epsilon}\,\sqrt{\Delta_\theta{\mathcal O}}\right]^2}{\langle\mathcal O\rangle_\theta}, \text { when } \frac{\sqrt{1-\epsilon}}{\sqrt \epsilon}\geq \frac{\sqrt{\Delta_\theta \mathcal O}}{{\langle\mathcal O\rangle_\theta}}.
\end{equation}
Therefore,
\begin{equation}
    \langle\mathcal O\rangle_\theta- \langle\mathcal O\rangle_0\leq 2\sqrt{\epsilon(1-\epsilon)\,\Delta_\theta\mathcal O} +\epsilon\Big(\langle\mathcal O\rangle_\theta - \frac{\Delta_\theta\mathcal O}{\langle\mathcal O\rangle_\theta}\Big),
\end{equation}
when $\frac{\sqrt{1-\epsilon}}{\sqrt \epsilon}\geq \frac{\sqrt{\Delta_\theta \mathcal O}}{{\langle\mathcal O\rangle_\theta}}$.

\section{Trace basis for the $SU(2)$ minimal BMN model}
\label{app:minimal-bmn-basis}
\paragraph{} To construct the trace basis used in
Eq.~\eqref{N2SymmetryAwareAnsatz}, we consider polynomial
single- and multi-trace operators built from $Z=X_1 +iX_2$,
$\bar Z=X_1-iX_2$, and $\Lambda^\dagger$, with the charges
given by
\begin{equation}
    q(Z)=+1,\qquad q(\bar Z)=-1,\qquad q(\Lambda^\dagger)=+\tfrac12,\qquad q(\Lambda)=-\tfrac12.
\end{equation}
Each matrix can be expanded in the $SU(2)$ generators:
$Z=z_aT^a$, $\bar Z=\bar z_aT^a$, and
$\Lambda^\dagger=c_a^\dagger T^a$.
With $T^a=\sigma^a/\sqrt2$, normalized so that
$\operatorname{Tr}(T^aT^b)=\delta_{ab}$, these generators satisfy
\begin{equation}
    T^aT^b=\frac12\delta_{ab}\mathbb I
          +\frac{i}{\sqrt2}\epsilon_{abc}T^c.
    \label{eq:app-generator-product}
\end{equation}
Repeated application of this relation reduces longer traces to sums of products
of traces containing at most three matrices. The
$\delta_{ab}$ and $\epsilon_{abc}$ contractions correspond
to traces of two and three matrices, respectively. Since all three matrices are traceless,
words of length one correspond to vanishing traces.

\paragraph{}
Further simplifications follow from the Cayley--Hamilton
relations discussed in Sec.~\ref{TraceOperatorBasis}.
For traceless $2\times2$ bosonic matrices $A,B$,
\begin{equation}
    A^2=\frac12\operatorname{Tr}(A^2)\mathbb I,
    \qquad
    AB+BA=\operatorname{Tr}(AB)\mathbb I.
\end{equation}
These relations remove repeated bosonic factors and establish a canonical order for $Z$ and $\bar Z$. For $SU(2)$, the three fermionic creation operators restrict
the even-parity sector to $n_f=0$ and $n_f=2$.
Combining this restriction with graded cyclicity,
tracelessness, and fermionic anticommutation leaves the
following representatives inside nonvanishing traces,
\begin{equation}
\begin{aligned}
    \text{length two:}\quad&
    Z^2,\; \bar Z^2,\; Z\bar Z,\;
    Z\Lambda^\dagger,\; \bar Z\Lambda^\dagger,
    \\
    \text{length three:}\quad&
    Z\bar Z\Lambda^\dagger,\;
    Z(\Lambda^\dagger)^2,\;
    \bar Z(\Lambda^\dagger)^2.
\end{aligned}
\end{equation}
The traces of $Z^2$ and $\bar Z^2$ remain as scalar factors,
even though the matrices themselves reduce to multiples of
the identity. By contrast,
$\operatorname{Tr}[(\Lambda^\dagger)^2]=0$,
and the Cayley--Hamilton relations imply that all purely
bosonic cubic traces, as well as
$\operatorname{Tr}(Z^2\Lambda^\dagger)$ and
$\operatorname{Tr}(\bar Z^2\Lambda^\dagger)$, vanish.
One-fermion traces are retained because products of two such
traces contribute to the even-parity sector. 
\subsection{Simplifying Bosonic Traces}
\paragraph{} According to the arguments above the bosonic traces can  be generated by
\begin{equation}
    u = \operatorname{Tr}\left (Z^2\right),\,v = \operatorname{Tr}\left (\bar Z^2\right),\, s=\operatorname{Tr}\left(Z\bar  Z\right).
\end{equation}
    so any bosonic invariant is a polynomial in $u$, $v$, $s$. Since $q(u)=2$, $q(v)=-2$ and $q(s)=0$, a monomial $u^n v^m w^\ell$ is neutral only if $n=m$, so every neutral invariant is a function of $uv$ and $s$. Since, $\operatorname{Tr}[Z,\bar Z]^2= 2(s^2-uv)$, then the invariant traces are a function of
    \begin{equation}\label{eq:InvariantBosonicTraces}
        \operatorname{Tr}\left ( [Z,\bar Z]^2\right),\quad \operatorname{Tr}\left ( Z\bar Z\right).
    \end{equation}

\subsection{Simplifying Fermionic Traces}

\paragraph{}
For brevity, write $F=\Lambda^\dagger$ and define
\begin{equation}
\begin{aligned}
    P&=\operatorname{Tr}(ZF),\qquad
    Q=\operatorname{Tr}(\bar ZF),\qquad
    R=\operatorname{Tr}(Z\bar ZF),\\
    A&=\operatorname{Tr}(ZF^2),\qquad
    B=\operatorname{Tr}(\bar ZF^2).
\end{aligned}
\end{equation}
The trace reduction above implies that every operator containing
exactly two fermions is a linear combination of
$A,B,PQ,PR,QR$, with polynomial coefficients in $u,v,w$.
Indeed, the fermions either occur in the same trace, giving $A$
or $B$, or in two separate one-fermion traces. The latter are
generated by $P,Q,R$, whose squares vanish and whose products
change sign when their order is reversed.

\paragraph{}
The products $PR$ and $QR$ can be reduced further by introducing
the dual two-fermion operators
\begin{equation}\label{eq:DualFermions}
    \widetilde c_a=\epsilon_{abc}c_b^\dagger c_c^\dagger,
    \qquad
    c_b^\dagger c_c^\dagger
       =\frac12\epsilon_{abc}\widetilde c_a.
\end{equation}
Using $\operatorname{Tr}(T^aT^bT^c)=i\epsilon_{abc}/\sqrt2$ gives
\begin{equation}
    A=\frac{i}{\sqrt2}z_a\widetilde c_a,
    \qquad
    B=\frac{i}{\sqrt2}\bar z_a\widetilde c_a.
\end{equation}
Contracting the two epsilon tensors in $PR$ then yields
\begin{equation}
    PR=\frac{i}{2\sqrt2}
       \bigl[(z_b\bar z_b)z_a-(z_bz_b)\bar z_a\bigr]
       \widetilde c_a
      =\frac12(wA-uB),
\end{equation}
where $u=z_az_a$, $v=\bar z_a\bar z_a$, and
$s=z_a\bar z_a$, with repeated adjoint indices summed.
The same contraction with $P$ replaced by $Q$ gives
\begin{equation}
    QR=\frac12(vA-sB).
\end{equation}
Consequently, only $A,B,PQ$ are needed before imposing the
$SO(2)$ charge constraint.

\paragraph{}
Their charges are
\begin{equation}
    q(A)=2,\qquad q(B)=0,\qquad q(PQ)=1.
\end{equation}
Since $u,v,w$ have even charges, no product of bosonic traces
can make $PQ$ neutral. The coefficients multiplying $B$ must
have charge zero and are therefore polynomials in $w$ and $uv$.
Those multiplying $A$ must have charge $-2$: every such monomial
has the form $u^n v^{n+1}s^\ell=v(uv)^n s^\ell$.
Thus every neutral two-fermion trace operator can be written as
\begin{equation}
\begin{aligned}
    \mathcal O^{(n_f=2,M=0)}
    ={}&f_1(w,uv)\operatorname{Tr}
        (\bar Z\Lambda^\dagger\Lambda^\dagger)+f_2(w,uv)\operatorname{Tr}(\bar Z^2)
        \operatorname{Tr}(Z\Lambda^\dagger\Lambda^\dagger),
\end{aligned}
\end{equation}
where $f_1$ and $f_2$ are polynomials. These are the two
fermionic trace structures used in Eq.~\eqref{N2SymmetryAwareAnsatz}.

\section{Spectral solution of the ground state BPS equations}\label{app:ExactDiag}
\begin{figure}[t]
    \centering
    \includegraphics[width=0.9\linewidth]{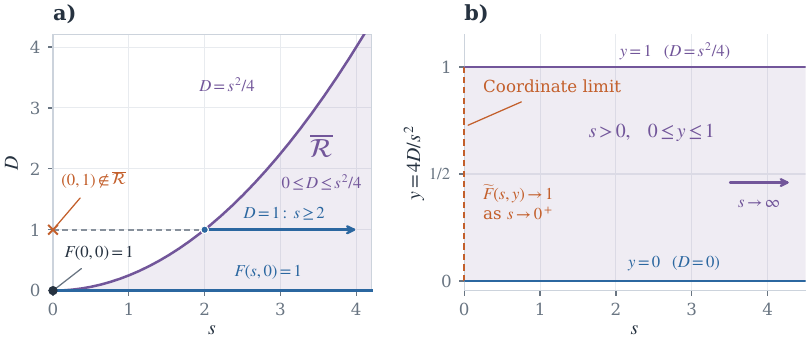}
    \caption{
    Domain of the invariant coordinates used to solve the ground state BPS
    equations.
    (a) The physical region $\overline{\mathcal R}$ is defined by
    $s \geq 0$ and $0 \leq D \leq s^2/4$.
    (b) For $s>0$, the transformation $y=4D/s^2$ maps this region
    to the semi-infinite strip $0 \leq y \leq 1$.}
    \label{fig:RegionPDE}
\end{figure}

\paragraph{}In this appendix we obtain the ground state of the $SU(2)$ model from the condition that it is annihilated by the supercharges, and solve the resulting equation with a spectral method. Throughout this appendix we expand the matrices in terms of the generators
\begin{equation}
    X_1=x_aT^a,\qquad X_2=y_aT^a,\qquad Z=z_aT^a,\qquad \Lambda^\dagger=c_a^\dagger T^a,\qquad z_a=x_a+iy_a,
\end{equation}
and $\operatorname{Tr}(T^aT^b)=\delta_{ab}$. The two bosonic invariants of Eq.~\eqref{eq:InvariantBosonicTraces} are
\begin{equation}
    s=\operatorname{Tr}\left(Z\bar Z\right)=\boldsymbol x^2+\boldsymbol y^2,\qquad
    D=\frac18\operatorname{Tr}\left([Z,\bar Z]^2\right)
     =-\frac12\operatorname{Tr}\left([X_1,X_2]^2\right)
     =|\boldsymbol x\times\boldsymbol y|^2.
\end{equation}
The form of the state is fixed by the symmetries. With three fermionic modes, $M=0$ allows only $n_f=0$ and $n_f=2$ (appendix~\ref{app:minimal-bmn-basis}). The vacuum $\ket0$ is an $SU(2)$ singlet, whereas the three two-fermion states transform as a vector. A general state in the $SU(2)$-singlet, $M=0$ sector can therefore be written as
\begin{equation}
    \ket{\tilde \Psi} = \phi_0 \left[F\ket{0}+\frac{i}{\sqrt{2}}v_a\ket{a}\right], \qquad
    \ket{a}=\frac{1}{2}\epsilon_{abc}c^\dagger_b c^\dagger_c\ket{0}=\frac12\,\widetilde c_a\ket{0},
\end{equation}
where $F$ charge-$0$ scalar and $v_a$ is a vector of charge $-1$, which compensates the charge $+1$ of $\ket a$. Here $\widetilde c_a$ are the dual fermion bilinears of Eq.~\eqref{eq:DualFermions}, the states $\ket{a}$ are orthonormal, and
\begin{equation}
    \phi_0 = \pi^{-3/2} e^{-s/2}
\end{equation}
is the normalized ground state at $g=0$.
In our conventions, the supercharge of the $SU(2)$ minimal BMN model~\cite{Komatsu:2024vmr} is
\begin{equation}
    \mathcal Q=\operatorname{Tr}\!\left[\left(i\bar Z-2P_Z\right)\Lambda^\dagger-\frac{ig}{2}[Z,\bar Z]\Lambda\right],
\end{equation}
with $P_Z=-i\,T^a\partial_{z_a}$, and the ground state obeys the BPS conditions
\begin{equation}
    \mathcal Q\ket{\tilde \Psi}=\mathcal Q^\dagger \ket{\tilde \Psi}=0 .
\end{equation}
These conditions fix $\boldsymbol v$ in terms of $F$, 
\begin{equation}\label{eq:vFromF}
\boldsymbol v
=\frac1g\left[
\Big(2\partial_D F+\frac{s}{D}\partial_s F\Big)\boldsymbol{\bar z}
-\frac{\partial_s F}{D}\operatorname{Tr}(\bar Z^2)\,\boldsymbol z
\right],
\end{equation}
and reduce to a single equation for $F$,
\begin{equation}\label{eq:OperatorEqF}
\mathcal A F(s,D;g) = \frac{g^2}{2}DF,\qquad
\mathcal{A}\equiv sD\partial^2_D+4D\partial_s\partial_D-2D\partial_D +s\partial_s^2+(1-s)\partial_s,
\end{equation}
inside the region, see fig.~\ref{fig:RegionPDE}(a),
\begin{equation}
     \bar{\mathcal{R}} = \left \{ (s,D):s \geq 0,\, 0\leq D\leq\frac{s^2}{4}\right\}.
\end{equation}

\paragraph{} Equation~\eqref{eq:OperatorEqF} must be supplemented by a condition on $D=0$. The condition follows from normalizability. The norm of the wavefunction can be written as
\begin{equation}\label{eq:BPSNorm}
    \braket{\tilde\Psi}
    =2\int_{\bar{\mathcal R}}ds\,dD\;e^{-s}
    \left\{F^2+\frac{2}{g^2}\left[s\Big(\partial_DF+\frac{2}{s}\partial_sF\Big)^2+\frac{s^2-4D}{sD}\,(\partial_sF)^2\right]\right\},
\end{equation}
where the term proportional to $1/g^2$ is $\frac12|\boldsymbol v|^2$. Both terms in the square bracket are non-negative, and the last one is integrable at $D=0$ only if
\begin{equation}
    \partial_sF(s,0)=0 .
\end{equation}
Hence $F$ is constant along $D=0$. We fix the overall normalization by $F(0,0)=1$ and obtain
\begin{equation}\label{eq:BoundaryCondition}
F(s,D;g)\bigg|_{D=0}=1 .
\end{equation}

\begin{figure}[t]  
    \centering
    \includegraphics[width=0.8\linewidth]{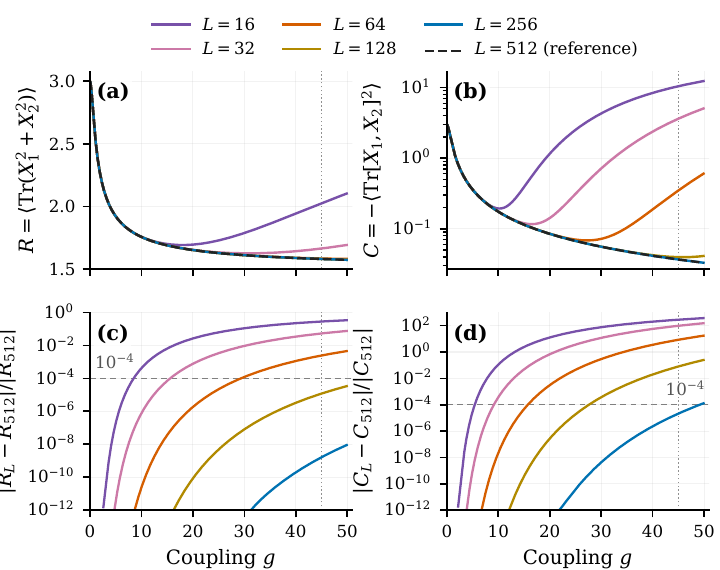}
\caption{Basis-cutoff convergence of ground state observables in the $SU(2)$ minimal BMN model. Panels (a,b) show
$R=\langle\mathrm{Tr}(X_1^2+X_2^2)\rangle$ and
$C=-\langle\mathrm{Tr}[X_1,X_2]^2\rangle$ as functions of the coupling
$g$, for $L=16,32,64,128,256,512$. The black dashed curves denote
the $L=512$ results, used as the numerical reference for the NQS
comparisons. Panels (c,d) show the relative differences
$|O_L-O_{512}|/|O_{512}|$, with $O=R,C$, on logarithmic scales.
Horizontal dashed lines mark $10^{-4}$, and vertical dotted lines
mark $g=45$; differences below $10^{-12}$ are omitted.
At $g=45$, the relative differences between $L=256$ and $L=512$
are $1.62\times10^{-9}$ for $R$ and $2.11\times10^{-5}$ for $C$.}
\label{fig:bps-cutoff-convergence}
\end{figure}

\paragraph{}It is convenient to use the coordinates $(s,y)$ with $y=4D/s^2\in[0,1]$, which map $\bar{\mathcal R}$ to a semi-infinite strip, see fig.~\ref{fig:RegionPDE}(b). In these coordinates Eq.~\eqref{eq:OperatorEqF} becomes
\begin{equation}
    \mathcal A' F = \frac{g^2}{8}\,y s^2F,\qquad
    \mathcal A' = s\partial^2_s+(1-s)\partial_s+\frac{4}{s}\left[y(1-y)\partial_y^2-y\partial_y\right].
\end{equation}
The operator $\mathcal A'$ has the eigenfunctions
\begin{equation}
\Phi_{m,n}(s,y)=\sqrt{\frac{2n\,m!}{(m+4n)!}}\;
s^{2n}L_m^{(4n)}(s)\,
yP_{n-1}^{(1,0)}(1-2y),
\qquad m\geq0,\quad n\geq1,
\end{equation}
where $L_m^{(\alpha)}$ are generalized Laguerre polynomials and $P_k^{(\alpha,\beta)}$ are Jacobi polynomials. They satisfy
\begin{equation}
\mathcal A'\Phi_{m,n}=-(m+2n)\Phi_{m,n},\qquad
\langle\Phi_{m,n},\Phi_{m',n'}\rangle_{\mathcal A}
=\delta_{mm'}\delta_{nn'},
\end{equation}
with the inner product
\begin{equation}
    \langle h ,f\rangle_{\mathcal A} = \int_0^{+\infty}ds\,e^{-s}\int_0^1 \frac{dy}{y}\, h^* f .
\end{equation}
Since $\Phi_{m,n}(s,0)=0$, the boundary condition~\eqref{eq:BoundaryCondition} is satisfied by the expansion
\begin{equation}
    F(s,y)=1 + \sum_{m\geq 0} \sum_{n\geq1} c_{mn}\Phi_{m,n}(s,y).
\end{equation}
Substituting it in the differential equation and projecting onto $\Phi_\alpha$, with $\alpha\equiv(m,n)$, gives
\begin{equation}
    \sum_{\beta}\langle \Phi_\alpha,\mathcal A'\Phi_\beta\rangle_{\mathcal A}\, c_\beta = \frac{g^2}{8}\langle\Phi_\alpha,ys^2\rangle_{\mathcal A}+\frac{g^2}{8}\sum_\beta\langle\Phi_\alpha,ys^2\Phi_\beta\rangle_{\mathcal A}\, c_\beta ,
\end{equation}
which is the inhomogeneous linear system
\begin{equation}
(E+g^2U)\boldsymbol c=-g^2\boldsymbol b,
\end{equation}
where
\begin{equation}
E_{\alpha\beta}=(m+2n)\delta_{\alpha\beta},
\quad
U_{\alpha\beta}
=\frac18\left\langle\Phi_\alpha,s^2y\,\Phi_\beta\right\rangle_{\mathcal A},
\qquad
b_\alpha
=\frac18\left\langle\Phi_\alpha,s^2y\right\rangle_{\mathcal A}.
\end{equation}
For the numerical calculation, we impose a rectangular cutoff, $L$, on the
basis indices, retaining $0\leq m\leq 3L$ and $1\leq n\leq L$.
The truncated expansion is therefore
\begin{equation}
    F_L(s,y;g)
    = 1+\sum_{n=1}^{L}\sum_{m=0}^{3L}
      c_{mn}(g)\,\Phi_{m,n}(s,y).
\end{equation}
After solving the linear system for $\boldsymbol c$, we use the resulting wavefunction to compute the expectation values of $\operatorname{Tr}(X_1^2)+\operatorname{Tr}(X_2^2)$ and $-\operatorname{Tr}([X_1,X_2]^2$. In figure~\ref{fig:bps-cutoff-convergence} we study the observables as functions of the cutoff. We use $L=512$ as the reference for the comparison with the NQS results. 

\bibliographystyle{JHEP}
\bibliography{main}

@article{Amari1998,
  author  = {Amari, S.},
  title   = {Natural Gradient Works Efficiently in Learning},
  journal = {Neural Computation},
  volume  = {10},
  pages   = {251},
  year    = {1998},
  doi     = {10.1162/089976698300017746}
}

@article{StokesQNG2020,
  author  = {Stokes, J. and Izaac, J. and Killoran, N. and Carleo, G.},
  title   = {Quantum Natural Gradient},
  journal = {Quantum},
  volume  = {4},
  pages   = {269},
  year    = {2020},
  doi     = {10.22331/q-2020-05-25-269}
}

@article{CarleoTroyer2017,
  author  = {Carleo, G. and Troyer, M.},
  title   = {Solving the Quantum Many-Body Problem with Artificial Neural Networks},
  journal = {Science},
  volume  = {355},
  pages   = {602},
  year    = {2017},
  doi     = {10.1126/science.aag2302}
}

@article{Han:2020ilf,
    author        = "Han, Xizhi and Hartnoll, Sean A.",
    title         = "{Deep Quantum Geometry of Matrices}",
    eprint        = "1906.08781",
    archivePrefix = "arXiv",
    primaryClass  = "hep-th",
    doi           = "10.1103/PhysRevX.10.011069",
    journal       = "Phys. Rev. X",
    volume        = "10",
    number        = "1",
    pages         = "011069",
    year          = "2020"
}

@article{Han:2021wds,
    author        = "Han, Xizhi and Rinaldi, Enrico",
    title         = "{Neural quantum states for supersymmetric quantum gauge theories}",
    eprint        = "2112.05333",
    archivePrefix = "arXiv",
    primaryClass  = "hep-th",
    note          = "{Presented at the 4th Workshop on Machine Learning and the Physical Sciences (ML4PS), NeurIPS 2021}",
    month         = "12",
    year          = "2021"
}

@article{Rinaldi:2021jbg,
    author        = "Rinaldi, Enrico and Han, Xizhi and Hassan, Mohammad and Feng, Yuan and Nori, Franco and McGuigan, Michael and Hanada, Masanori",
    title         = "{Matrix-Model Simulations Using Quantum Computing, Deep Learning, and Lattice Monte Carlo}",
    eprint        = "2108.02942",
    archivePrefix = "arXiv",
    primaryClass  = "hep-th",
    doi           = "10.1103/PRXQuantum.3.010324",
    journal       = "PRX Quantum",
    volume        = "3",
    number        = "1",
    pages         = "010324",
    year          = "2022"
}

@article{Bodendorfer:2024zaf,
    author        = "Bodendorfer, Norbert and Oktay, Onur and Gautam, Vaibhav and Hanada, Masanori and Rinaldi, Enrico",
    title         = "{Variational Monte Carlo with Neural Network Quantum States for Yang-Mills Matrix Model}",
    eprint        = "2409.00398",
    archivePrefix = "arXiv",
    primaryClass  = "hep-th",
    doi           = "10.1103/t8m6-zhrm",
    journal       = "Phys. Rev. D",
    volume        = "112",
    number        = "4",
    pages         = "046010",
    year          = "2025"
}

@article{Haber:2019sgz,
    author = "Haber, Howard E.",
    title = "{Useful relations among the generators in the defining and adjoint representations of SU(N)}",
    eprint = "1912.13302",
    archivePrefix = "arXiv",
    primaryClass = "hep-ph",
    doi = "10.21468/SciPostPhysLectNotes.21",
    journal = "SciPost Phys. Lect. Notes",
    volume = "21",
    pages = "1",
    year = "2021"
}

@article{Banks:1996vh,
    author        = "Banks, T. and Fischler, W. and Shenker, S. H. and Susskind, L.",
    title         = "{M theory as a matrix model: A Conjecture}",
    eprint        = "hep-th/9610043",
    archivePrefix = "arXiv",
    primaryClass  = "hep-th",
    doi           = "10.1103/PhysRevD.55.5112",
    journal       = "Phys. Rev. D",
    volume        = "55",
    pages         = "5112--5128",
    year          = "1997"
}

@article{Berenstein:2002jq,
    author        = "Berenstein, David Eliecer and Maldacena, Juan Martin and Nastase, Horatiu Stefan",
    title         = "{Strings in flat space and pp waves from N=4 super Yang-Mills}",
    eprint        = "hep-th/0202021",
    archivePrefix = "arXiv",
    primaryClass  = "hep-th",
    doi           = "10.1088/1126-6708/2002/04/013",
    journal       = "JHEP",
    volume        = "04",
    pages         = "013",
    year          = "2002"
}

@article{Anagnostopoulos:2007fw,
    author        = "Anagnostopoulos, Konstantinos N. and Hanada, Masanori and Nishimura, Jun and Takeuchi, Shingo",
    title         = "{Monte Carlo studies of supersymmetric matrix quantum mechanics with sixteen supercharges at finite temperature}",
    eprint        = "0707.4454",
    archivePrefix = "arXiv",
    primaryClass  = "hep-th",
    doi           = "10.1103/PhysRevLett.100.021601",
    journal       = "Phys. Rev. Lett.",
    volume        = "100",
    pages         = "021601",
    year          = "2008"
}

@article{Catterall:2008yz,
    author        = "Catterall, Simon and Wiseman, Toby",
    title         = "{Black hole thermodynamics from simulations of lattice Yang-Mills theory}",
    eprint        = "0803.4273",
    archivePrefix = "arXiv",
    primaryClass  = "hep-th",
    doi           = "10.1103/PhysRevD.78.041502",
    journal       = "Phys. Rev. D",
    volume        = "78",
    pages         = "041502",
    year          = "2008"
}

@article{Hanada:2008ez,
    author        = "Hanada, Masanori and Hyakutake, Yoshifumi and Nishimura, Jun and Takeuchi, Shingo",
    title         = "{Higher derivative corrections to black hole thermodynamics from supersymmetric matrix quantum mechanics}",
    eprint        = "0811.3102",
    archivePrefix = "arXiv",
    primaryClass  = "hep-th",
    doi           = "10.1103/PhysRevLett.102.191602",
    journal       = "Phys. Rev. Lett.",
    volume        = "102",
    pages         = "191602",
    year          = "2009"
}

@article{Han:2020bkb,
    author        = "Han, Xizhi and Hartnoll, Sean A. and Kruthoff, Jorrit",
    title         = "{Bootstrapping Matrix Quantum Mechanics}",
    eprint        = "2004.10212",
    archivePrefix = "arXiv",
    primaryClass  = "hep-th",
    doi           = "10.1103/PhysRevLett.125.041601",
    journal       = "Phys. Rev. Lett.",
    volume        = "125",
    number        = "4",
    pages         = "041601",
    year          = "2020"
}

@article{Kazakov:2021lel,
    author        = "Kazakov, Vladimir and Zheng, Zechuan",
    title         = "{Analytic and numerical bootstrap for one-matrix model and ``unsolvable'' two-matrix model}",
    eprint        = "2108.04830",
    archivePrefix = "arXiv",
    primaryClass  = "hep-th",
    doi           = "10.1007/JHEP06(2022)030",
    journal       = "JHEP",
    volume        = "06",
    pages         = "030",
    year          = "2022"
}

@article{Berenstein:2021loy,
    author        = "Berenstein, David and Hulsey, George",
    title         = "{Bootstrapping Simple QM Systems}",
    eprint        = "2108.08757",
    archivePrefix = "arXiv",
    primaryClass  = "hep-th",
    year          = "2021"
}

@article{Lin:2024vvg,
    author        = "Lin, Henry W. and Zheng, Zechuan",
    title         = "{Bootstrapping ground state correlators in matrix theory. Part I}",
    eprint        = "2410.14647",
    archivePrefix = "arXiv",
    primaryClass  = "hep-th",
    doi           = "10.1007/JHEP01(2025)190",
    journal       = "JHEP",
    volume        = "01",
    pages         = "190",
    year          = "2025"
}

@article{Komatsu:2024vmr,
    author        = "Komatsu, Shota and Martina, Adrien and Penedones, Joao and Suchel, No\'e and Vuignier, Antoine and Zhao, Xiang",
    title         = "{Gravity from quantum mechanics of finite matrices}",
    eprint        = "2401.16471",
    archivePrefix = "arXiv",
    primaryClass  = "hep-th",
    doi           = "10.1007/JHEP04(2025)169",
    journal       = "JHEP",
    volume        = "04",
    pages         = "169",
    year          = "2025"
}

@article{pfau2024accurate,
  author  = {Pfau, David and Axelrod, Simon and Sutterud, Halvard
             and von Glehn, Ingrid and Spencer, James S.},
  title   = {Accurate computation of quantum excited states
             with neural networks},
  journal = {Science},
  volume  = {385},
  number  = {6711},
  pages   = {eadn0137},
  year    = {2024},
  doi     = {10.1126/science.adn0137},
  eprint  = {2308.16848},
  archivePrefix = {arXiv},
  primaryClass  = {physics.comp-ph}
}

@incollection{Becca2019VMC,
  author    = {Becca, Federico},
  title     = {Variational Wave Functions for Strongly
               Correlated Fermionic Systems},
  booktitle = {Many-Body Methods for Real Materials},
  editor    = {Pavarini, Eva and Koch, Erik and Zhang, Shiwei},
  series    = {Modeling and Simulation},
  volume    = {9},
  chapter   = {5},
  publisher = {Forschungszentrum J{\"u}lich},
  year      = {2019},
  url       = {https://www.cond-mat.de/events/correl19/manuscripts/becca.pdf}
}

@article{Choo2018Symmetries,
  author  = {Choo, Kenny and Carleo, Giuseppe and
             Regnault, Nicolas and Neupert, Titus},
  title   = {Symmetries and Many-Body Excitations
             with Neural-Network Quantum States},
  journal = {Phys. Rev. Lett.},
  volume  = {121},
  pages   = {167204},
  year    = {2018},
  doi     = {10.1103/PhysRevLett.121.167204}
}

@misc{HibatAllah2022,
  author        = {Hibat-Allah, Mohamed and Melko, Roger G. and
                   Carrasquilla, Juan},
  title         = {Supplementing Recurrent Neural Network Wave Functions
                   with Symmetry and Annealing to Improve Accuracy},
  year          = {2022},
  eprint        = {2207.14314},
  archivePrefix = {arXiv},
  primaryClass  = {cond-mat.dis-nn}
}

@article{Roth2023,
  author        = {Roth, Christopher and Szab{\'o}, Attila and
                   MacDonald, Allan H.},
  title         = {High-accuracy variational {Monte Carlo} for
                   frustrated magnets with deep neural networks},
  journal       = {Phys. Rev. B},
  volume        = {108},
  pages         = {054410},
  year          = {2023},
  doi           = {10.1103/PhysRevB.108.054410},
  eprint        = {2211.07749},
  archivePrefix = {arXiv},
  primaryClass  = {cond-mat.str-el}
}

@article{Luo2021Gauge,
  author        = {Luo, Di and Carleo, Giuseppe and
                   Clark, Bryan K. and Stokes, James},
  title         = {Gauge Equivariant Neural Networks
                   for Quantum Lattice Gauge Theories},
  journal       = {Phys. Rev. Lett.},
  volume        = {127},
  pages         = {276402},
  year          = {2021},
  doi           = {10.1103/PhysRevLett.127.276402},
  eprint        = {2012.05232},
  archivePrefix = {arXiv},
  primaryClass  = {cond-mat.str-el}
}

@article{Luo2023Gauge,
  author        = {Luo, Di and Chen, Zhuo and Hu, Kaiwen and
                   Zhao, Zhizhen and Hur, Vera Mikyoung and
                   Clark, Bryan K.},
  title         = {Gauge-invariant and anyonic-symmetric autoregressive
                   neural network for quantum lattice models},
  journal       = {Phys. Rev. Research},
  volume        = {5},
  pages         = {013216},
  year          = {2023},
  doi           = {10.1103/PhysRevResearch.5.013216},
  eprint        = {2101.07243},
  archivePrefix = {arXiv},
  primaryClass  = {cond-mat.str-el}
}

@article{Adams2021GaussianEnvelope,
  author        = {Adams, Corey and Carleo, Giuseppe and
                   Lovato, Alessandro and Rocco, Noemi},
  title         = {Variational Monte Carlo Calculations of
                   {$A \leq 4$} Nuclei with an Artificial
                   Neural-Network Correlator Ansatz},
  journal       = {Phys. Rev. Lett.},
  volume        = {127},
  pages         = {022502},
  year          = {2021},
  doi           = {10.1103/PhysRevLett.127.022502},
  eprint        = {2007.14282},
  archivePrefix = {arXiv}
}

@article{Bedaque2024GaussianEnvelope,
  author        = {Bedaque, Paulo F. and Kumar, Hersh and Sheng, Andy},
  title         = {Neural network solutions of bosonic quantum
                   systems in one dimension},
  journal       = {Phys. Rev. C},
  volume        = {109},
  pages         = {034004},
  year          = {2024},
  doi           = {10.1103/PhysRevC.109.034004},
  eprint        = {2309.02352},
  archivePrefix = {arXiv}
}

@article{Eckart:1930,
    author  = {Eckart, Carl},
    title   = {The Theory and Calculation of Screening Constants},
    journal = {Phys. Rev.},
    volume  = {36},
    number  = {5},
    pages   = {878--892},
    year    = {1930},
    month   = sep,
    doi     = {10.1103/PhysRev.36.878}
}

@incollection{Weinhold:1972,
    author    = {Weinhold, F.},
    title     = {Upper and Lower Bounds to Quantum-Mechanical Properties},
    booktitle = {Advances in Quantum Chemistry},
    volume    = {6},
    pages     = {299--331},
    publisher = {Academic Press},
    year      = {1972},
    doi       = {10.1016/S0065-3276(08)60549-3}
}

@article{Weinhold:1968,
    author  = {Weinhold, F.},
    title   = {Lower bounds to expectation values},
    journal = {J. Phys. A: Gen. Phys.},
    volume  = {1},
    number  = {3},
    pages   = {305--313},
    year    = {1968},
    doi     = {10.1088/0305-4470/1/3/301}
    }

@article{Kim:2006wg,
    author = "Kim, Nakwoo and Park, Jeong-Hyuck",
    title = "{Massive super Yang-Mills quantum mechanics: Classification and the relation to supermembrane}",
    eprint = "hep-th/0607005",
    archivePrefix = "arXiv",
    reportNumber = "MPP-2006-68",
    doi = "10.1016/j.nuclphysb.2006.10.005",
    journal = "Nucl. Phys. B",
    volume = "759",
    pages = "249--282",
    year = "2006"
}

@article{Sorella1998,
    author = "Sorella, Sandro",
    title = "{Green Function Monte Carlo with Stochastic Reconfiguration}",
    eprint = "cond-mat/9803107",
    archivePrefix = "arXiv",
    doi = "10.1103/PhysRevLett.80.4558",
    journal = "Phys. Rev. Lett.",
    volume = "80",
    pages = "4558--4561",
    year = "1998"
}

@article{Sorella2001,
    author = "Sorella, Sandro",
    title = "{Generalized Lanczos algorithm for variational quantum Monte Carlo}",
    eprint = "cond-mat/0009149",
    archivePrefix = "arXiv",
    doi = "10.1103/PhysRevB.64.024512",
    journal = "Phys. Rev. B",
    volume = "64",
    pages = "024512",
    year = "2001"
}

@article{Pateloudis:2022ijr,
    author = {Pateloudis, Stratos and Bergner, Georg and Hanada, Masanori and Rinaldi, Enrico and Sch{\"a}fer, Andreas and Vranas, Pavlos and Watanabe, Hiromasa and Bodendorfer, Norbert},
    collaboration = "Monte Carlo String/M-theory (MCSMC)",
    title = "{Precision test of gauge/gravity duality in D0-brane matrix model at low temperature}",
    eprint = "2210.04881",
    archivePrefix = "arXiv",
    primaryClass = "hep-th",
    doi = "10.1007/JHEP03(2023)071",
    journal = "JHEP",
    volume = "03",
    pages = "071",
    year = "2023"
}

@article{Bergner:2021goh,
    author = {Bergner, Georg and Bodendorfer, Norbert and Hanada, Masanori and Pateloudis, Stratos and Rinaldi, Enrico and Sch{\"a}fer, Andreas and Vranas, Pavlos and Watanabe, Hiromasa},
    collaboration = "Monte Carlo String/M-theory (MCSMC), MCSMC",
    title = "{Confinement/deconfinement transition in the D0-brane matrix model {\textemdash} A signature of M-theory?}",
    eprint = "2110.01312",
    archivePrefix = "arXiv",
    primaryClass = "hep-th",
    reportNumber = "LLNL-JRNL-824792, RIKEN-iTHEMS-Report-21, UTHEP-759, DMUS-MP-21/13",
    doi = "10.1007/JHEP05(2022)096",
    journal = "JHEP",
    volume = "05",
    pages = "096",
    year = "2022"
}

@misc{Matos:BMNBootstrap,
author = "Matos, Jos{\’e} and Vilas Boas, Jo{\~a}o and Zhao, Xiang",
title = "Bootstrapping the spectrum and ground states of {BMN} matrix models",
year ="To appear"
}

\end{document}